# Electronically driven ultrafast polarization in charge-ordered ferroelectric $YbFe_2O_4$

R. Fukaya[1,2*], L. T. M. Nguyen[2,3], M. Nasu[4], Y. Fujii[4], H. Fujinaga[4], T. Ishikawa[5], A. Sugisawa[5], X. Wang[5], K. Fujiwara[6], A. Asghar[2], S. Nozawa[1,2], H. Nakao[1,2], T. Osaka[7], N. Kida[7,8], Y. Kubota[7,9], T. Togashi[7,8], M. Yabashi[7,8], R. Kumai[1,2], S. Adachi[10], T. Fujii[4], N. Ikeda[11], Y. Okimoto[5*]

[1]*Institute of Materials Structure Science, High Energy Accelerator Research Organization (KEK), 1-1 Oho, Tsukuba, Ibaraki 305-0801, Japan*

[2]*Department of Materials Structure Science, The Graduate University for Advanced Studies (SOKENDAI), 1-1 Oho, Tsukuba, Ibaraki 305-0801, Japan*

[3]*Department of Engineering Physics, Ho Chi Minh City University of Technology and Engineering, 01 Vo Van Ngan, Thu Duc, Ho Chi Minh City, Vietnam*

[4]*Department of Applied Chemistry, Okayama University, 3-1-1 Tsushimanaka, Okayama 700-8530, Japan*

[5]*Department of Chemistry, Institute of Science Tokyo, 2-12-1 Meguro, Tokyo 152-8551, Japan*

[6]*National Institutes for Quantum and Radiological Science and Technology (QST), 1-1-1 Kouto, Sayo, Hyogo 679-5148, Japan*

[7]*RIKEN SPring-8 Center, 1-1-1 Kouto, Sayo-cho, Sayo-gun, Hyogo 679-5148, Japan*

[8]*Japan Synchrotron Radiation Research Institute (JASRI), 1-1-1 Kouto, Sayo-cho, Sayo-gun, Hyogo 679-5198, Japan*

[9]*Institute for Solid State Physics, The University of Tokyo, 5-1-5 Kashiwanoha, Kashiwa, Chiba 277-8581, Japan*

[10]*High Energy Accelerator Research Organization (KEK), 1-1 Oho, Tsukuba, Ibaraki 305-0801, Japan*

[11]*Graduate School of Natural Science and Technology, Okayama University, Okayama 700-8530, Japan*

*Corresponding authors; e-mail addresses: ryo.fukaya@kek.jp (R.F.); okimoto@chem.sci.isct.ac.jp (Y.O.)

# Abstract

Electronic ferroelectrics, in which polarization arises from charge ordering rather than ionic displacement, offer the prospect of ultrafast switching. However, whether the polarization response is temporally distinct from lattice dynamics remains unclear. Here, femtosecond-to-nanosecond time-resolved X-ray diffraction combined with second-harmonic generation measurements reveal the photoinduced polarization dynamics in charge-ordered ferroelectric $YbFe_2O_4$ thin films. The second-harmonic signal, which directly probes the in-plane polarization, and the charge-order superlattice reflection collapse within ~100 fs, whereas lattice distortion, an acoustic strain wave propagating through the film, develops over ~15 ps. A coherent oscillation at ~1.4 THz in the charge-order reflection is consistent with a phonon mode that follows, not drives, charge-order melting. However, the superlattice intensity continues to independently decay over a timescale of ~1 ns, suggesting charge hopping between the $Fe^{3+}$-rich and $Fe^{2+}$-rich sheets within each bilayer. These results establish that the initial polarization response in an electronic ferroelectric is driven by electronic processes, with lattice dynamics following on distinct, hierarchical timescales.

# Introduction

Ultrashort optical pulses provide a powerful nonequilibrium approach for controlling the macroscopic properties of quantum materials, in which electronic, lattice, orbital, and spin degrees of freedom are delicately balanced[1]. When one of these degrees of freedom is selectively perturbed on a timescale shorter than that required for the system to re-equilibrate, light can drive materials into transient or metastable states that are inaccessible under equilibrium conditions, including phonon-driven insulator-to-metal transitions[2], transient light-induced superconductivity[3], persistent hidden electronic phases[4], and transiently enhanced magnetic order[5]. In each case, an important question is to what extent the transition is driven directly by the electronic system rather than mediated by slower structural reorganization of the lattice. The answer depends on the phenomenon and degrees of freedom involved and is essential for understanding the underlying microscopic mechanisms and ultimately controlling material functionality on the shortest possible timescales[6].

Ferroelectric polarization is a particularly compelling target for ultrafast control, both as a fundamental probe of the microscopic origin of ferroelectricity and for its potential applications in high-speed memory and photonics[7]. In conventional ferroelectrics, polarization arises from a static symmetry-breaking displacement of ions along a polar phonon coordinate; thus, its dynamics are dependent on and ultimately limited by the inertia of the lattice. Above-bandgap photoexcitation can reduce the polarization magnitude faster than the ions can move by transferring charge between the displaced ions[8]; however, the polar distortion that defines the ordered state itself evolves only on lattice timescales. Femtosecond X-ray diffraction directly resolves this coupling in ferroelectric perovskite thin films and superlattices. For example, the polarization (soft-mode) response lags the driven lattice strain by several hundred femtoseconds in a $PbZr_{0.2}Ti_{0.8}O_3/SrRuO_3$ superlattice[9], and photoinduced changes in the polarization-coupled tetragonality of $PbTiO_3$ thin films develop on the acoustically limited picosecond timescale determined by the film’s sound-transit time[10]. Similarly, a terahertz-field-driven transient rotation of the polarization in $BaTiO_3$ thin films is directly resolved through picosecond displacements of Ti ions[11]. Furthermore, mid-infrared- or terahertz-driven phonon excitation in $LiNbO_3$ and $SrTiO_3$ shows that even coherent light-driven polarization control—whether mediated by a coupled auxiliary phonon mode[12] or applied directly to the polar phonon mode itself[13–15]—proceeds through the underlying lattice vibrations. Electronic ferroelectrics offer an alternative: in these materials, spontaneous polarization arises from the ordering of electronic charges rather than large ionic displacements. This concept has been demonstrated in different material classes, including rare-earth iron oxides[16] and organic charge-transfer salts[17,18]. In an organic dimer-Mott insulator, an intense terahertz field has been shown to induce a polar charge order from a non-polar phase[19]. Because polarization in these systems can, in principle, be altered by moving electrons rather than much heavier ions, electronic ferroelectrics have been proposed as a route to polarization switching that could exceed the lattice-imposed speed limit, potentially at low fields[7] and on ultrashort timescales[18,20–22].

Rare-earth iron oxides, $RFe_2O_4$ ($R$ = rare-earth element or Y), are the archetypal experimental realization of this concept[16]. In these materials, $Fe^{2+}$ and $Fe^{3+}$ ions order within triangular-lattice bilayers (“W layers”) composed of edge-sharing $FeO_5$ bipyramids, which are separated by rare-earth-oxide spacer layers (Fig. 1a). Geometric frustration on the triangular lattice prevents the formation of a simple checkerboard arrangement. Instead, $Fe^{2+}$ and $Fe^{3+}$ ions segregate into $Fe^{3+}$-rich and $Fe^{2+}$-rich sheets within each W layer, resulting in unequal mean valences between the two sheets (Fig. 1b).

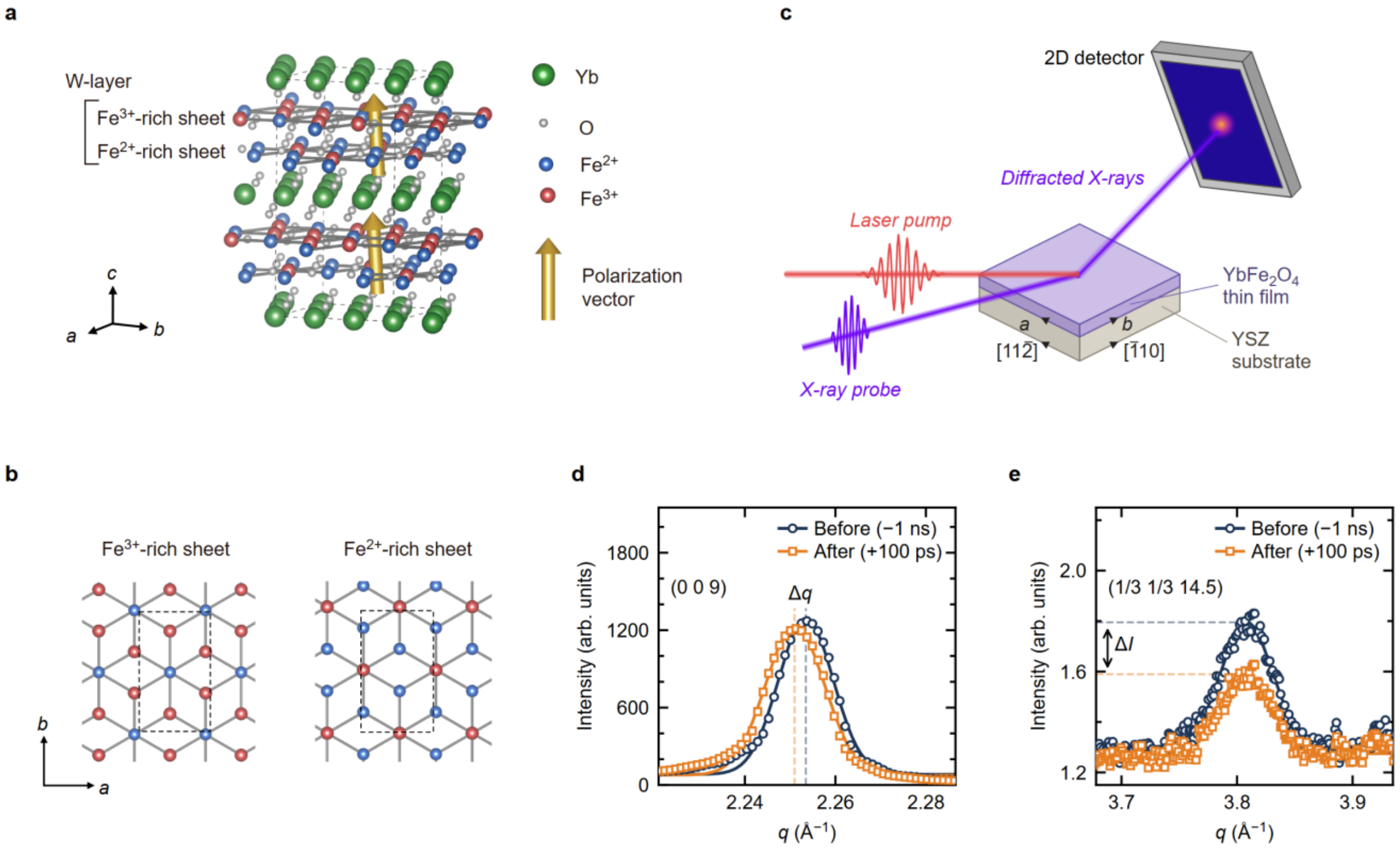

**Fig. 1 | Electronic ferroelectric $YbFe_2O_4$: crystal structure, time-resolved X-ray diffraction setup, and transient diffraction fingerprints of the lattice and charge order.** **a** Crystal structure of $YbFe_2O_4$ showing two adjacent W layers, each comprising an $Fe^{3+}$-rich sheet and an $Fe^{2+}$-rich sheet (bracket), separated by rare-earth-oxide (Yb–O) spacer layers. The net polarization, tilted away from the $c$ axis within the $ac$ plane, is indicated by the gold arrow. **b** In-plane ($ab$-plane) triangular-lattice arrangement of $Fe^{3+}$ (red) and $Fe^{2+}$ (blue) ions in the $Fe^{3+}$-rich sheet and the $Fe^{2+}$-rich sheet of a W layer. Dashed lines outline the unit cell. **c** Schematic of the time-resolved X-ray diffraction experiment. Optical pump (red) and X-ray probe (purple) pulses are incident on the $YbFe_2O_4$ thin film grown on a YSZ(111) substrate. The in-plane crystallographic axes, $a$ and $b$, are aligned with the substrate $[11\bar{2}]$ and $[\bar{1}10]$ directions, respectively. Diffracted X-rays are recorded using a two-dimensional detector. **d** Diffraction profiles of the (0 0 9) fundamental reflection before (−1 ns, navy circles) and after (+100 ps, orange squares) photoexcitation at 3.7 mJ $cm^{-2}$, measured using SR. Solid lines represent Gaussian fits to the data. The peak position shifts by $\Delta q$. **e** Diffraction profiles of the (1/3 1/3 14.5) charge-order superlattice reflection before (−1 ns, navy circles) and after (+100 ps, orange squares) photoexcitation at 3.7 mJ $cm^{-2}$, measured using SR. Solid lines represent Gaussian fits to the data. The peak intensity decreases by $\Delta I$.

Model calculations for the frustrated triangular bilayer have shown that this polar charge-ordering configuration is stabilized over competing non-polar arrangements[23,24]. The resulting charge imbalance gives rise to a net electric polarization that tilts away from the layer-stacking axis below the charge-ordering temperature[16,25] (Fig. 1a). In $YbFe_2O_4$, a three-dimensional charge order develops below ~400 K, yielding a point-charge-model polarization of ~12.9 $\mu C\ cm^{-2}$, tilted ~16.5° from the *c* axis. This charge order produces a characteristic set of superlattice reflections in X-ray and neutron diffraction, providing a direct real-space fingerprint of the $Fe^{2+}/Fe^{3+}$ arrangement. These structural probes are distinct from, yet complementary to, optical techniques such as second-harmonic generation (SHG), which probe the macroscopic symmetry-breaking polarization[25]. The polar nature of the charge order has been debated for $LuFe_2O_4$, where X-ray structural refinements have been argued to favor non-polar charge-order configurations involving either antiferroelectrically stacked polar bilayers[26] or charged non-polar bilayers[27]. By contrast, for $YbFe_2O_4$, the combination of SHG polarimetry and neutron diffraction has directly established a polar *Cm*-symmetric charge-ordered ground state[25]. Recent experimental studies suggest that the charge-order-driven polarization can be reversed by applying an external electric field[28] or electric current pulses[29].

Reflecting this potential, initial ultrafast studies on $RFe_2O_4$ compounds reported signatures consistent with electronically driven polarization responses. Femtosecond time-resolved SHG measurements on bulk $LuFe_2O_4$ single crystals revealed an anisotropic response: the in-plane polarization component collapses within hundreds of femtoseconds, whereas the out-of-plane component, after an initial decrease, transiently increases beyond its equilibrium value within ~0.2 ps[22]. In another study, intense terahertz fields were shown to transiently enhance and rotate the SHG response of bulk $LuFe_2O_4$ on sub-picosecond timescales[30]. Both observations indicated the possibility of controlling polarization on timescales far shorter than those accessible through conventional ion-displacive ferroelectric switching. However, both techniques probe the macroscopic polarization optically through the second-order nonlinear susceptibility of bulk single crystals; these techniques do not directly resolve the underlying $Fe^{2+}/Fe^{3+}$ charge-ordered superstructure or independently track the accompanying lattice response. Consequently, whether the observed ultrafast polarization dynamics are governed by the charge order itself, the associated lattice distortion, or a combination of the two remains an open question.

Time-resolved X-ray diffraction has proven to be particularly powerful for resolving such questions across a wide range of quantum materials because it directly tracks the evolution of the crystal structure through changes in the positions and intensities of Bragg and resonant superlattice reflections. By contrast, spectroscopic and all-optical probes, which primarily couple with the electronic system, access the structural response only indirectly. In several photoinduced insulator–metal transitions and charge-order-melting processes, this approach has directly resolved electronic-order propagating and melting ahead of the accompanying lattice response[31]. In magnetite, for instance, ultrafast X-ray diffraction has shown that the charge-orbital order of the Verwey-transition ground state collapses within 300 fs, together with the trimeron-associated atomic displacements, well before the monoclinic lattice distortion relaxes on the subsequent 1.5-ps timescale[32]. In a charge-ordered and orbitally ordered manganite, X-ray free-electron laser (XFEL) diffraction measurements of superlattice reflections have shown that the structural dynamics of the photoinduced transition are governed by a single time-dependent order parameter set by the electronic excitation[33]. Similarly, in organic electronic-type ferroelectric tetrathiafulvalene–*p*-chloranil, time-resolved X-ray diffraction has directly captured the photoinduced emergence of the macroscopic ferroelectric structural order[34].

Here, we address this question directly by combining femtosecond-to-nanosecond time-resolved X-ray diffraction, which is simultaneously sensitive to $Fe^{2+}/Fe^{3+}$ charge-order superlattice reflections and the crystal lattice, with time-resolved SHG measurements on epitaxial thin films of electronic ferroelectric $YbFe_2O_4$. This combined approach allows us to track the charge order, lattice, and macroscopic polarization responses of the same photoexcited state within a single self-consistent time frame, thereby distinguishing an electronically driven response from one governed by lattice dynamics. We find that both the charge-order superlattice reflection and the SHG intensity collapse within our ~100-fs instrument response, well before a measurable lattice distortion develops on a timescale of ~15 ps. Meanwhile, the charge order continues to melt on its own ~1-ns timescale, independently of the lattice response. These results establish that the initial ultrafast polarization response of an electronic ferroelectric is electronically driven, with lattice dynamics following on distinct, hierarchical timescales. They also position $YbFe_2O_4$ thin films as a model system for time-domain studies on charge-order-driven ferroelectricity.

# Results

## Thin-film sample and experimental approach

We investigate epitaxial $YbFe_2O_4$ thin films grown by radio-frequency magnetron sputtering on (111)-oriented yttria-stabilized zirconia (YSZ) single-crystal substrates, following a reactive-sputtering growth process previously shown to yield single-domain epitaxial $YbFe_2O_4$ films, free of the 60°-rotated twin domains that can otherwise form on the three-fold-symmetric YSZ(111) surface[35]. Second-harmonic-generation polarimetry on the film studied here confirms that it retains the same monoclinic *Cm* point-group symmetry as bulk $YbFe_2O_4$ single crystals. Furthermore, the film’s in-plane *a* and *b* crystallographic axes are locked to the YSZ $[11\bar{2}]$ and $[1\bar{1}0]$ substrate directions, respectively (Supplementary Note 2, Supplementary Fig. 3). These observations are consistent with previous reports on nominally identical films[36,37] and confirm that the polar W-layer structure is preserved in the thin-film form. For the film studied here, X-ray diffraction yields a *c*-axis lattice constant of ~25.11 Å (full unit-cell parameters are provided in Methods), and the film thickness is ~100 nm (Methods). Its static structural and charge-order characterization are presented in Supplementary Note 1 (Supplementary Figs. 1 and 2).

To capture the coupled charge-order, lattice, and polarization dynamics over timescales ranging from femtoseconds to nanoseconds, we combine time-resolved X-ray diffraction (Fig. 1c), performed using two complementary X-ray sources, with time-resolved SHG. Femtosecond-resolution measurements were performed using the SACLA XFEL (beamline BL3)[38,39], whereas measurements extending into the nanosecond regime were performed using synchrotron radiation (SR) at beamline AR-NW14A of the Photon Factory Advanced Ring (PF-AR)[40,41]. In all measurements, the sample was photoexcited at the $Fe^{2+} \rightarrow Fe^{3+}$ intersite charge-transfer transition energy (Methods), directly perturbing the valence-ordering degree of freedom responsible for charge order. This excitation scheme is identical to that used in previous time-resolved SHG studies of $LuFe_2O_4$[22].

## Fundamental and superlattice reflections

We follow the photoinduced lattice and charge-order dynamics using two complementary Bragg reflections (Figs. 1d and 1e). The (0 0 9) fundamental reflection, which is present in the average charge-disordered lattice, probes the $c$-axis lattice periodicity. According to Bragg’s law, its momentum transfer is $q_{(009)} = 2\pi \times 9/c$. Thus, any photoinduced change in the $c$-axis lattice constant appears directly as a shift in the peak position, $\Delta q(\mathrm{t})$. By tracking this shift as a function of pump–probe delay (Methods), we obtain the time evolution of the lattice constant. The three-fold periodic in-plane charge ordering of $Fe^{2+}$ and $Fe^{3+}$ within the W layer, together with its alternating stacking along the $c$ axis, gives rise to superlattice reflections at fractional indices $(1/3, 1/3, L+1/2)$[16,25]. These reflections are forbidden in the charge-disordered structure and therefore provide a structural signature unique to the three-dimensional charge-ordered phase. As these superlattice reflections originate from $Fe^{2+}/Fe^{3+}$ ordering, their structure factor reflects the difference in scattering factors between the two valence states, as demonstrated by resonant X-ray scattering[16]. Consequently, their intensity provides a sensitive probe of the degree of charge order, which we denote by the order parameter $\eta$. This sensitivity is complementary to but experimentally distinct from that of the fundamental reflection, which probes the average lattice periodicity. However, the same superlattice structure factor is also sensitive to the ionic displacement structurally coupled to the charge order: the intra-W-layer, anti-phase displacement between the $Fe^{2+}$-rich and $Fe^{3+}$-rich sheets, whose static charge-ordered equilibrium value we denote by $\delta$. Thus, the photoinduced fractional intensity change, $\Delta I/I(\mathrm{t})$, of the (1/3 1/3 $L$+1/2) reflection (Methods) can, in principle, reflect changes in both $\eta$ and the structurally coupled displacement. Diffraction profiles measured in the SR experiments before (−1 ns) and after (+100 ps) photoexcitation (Figs. 1d and 1e) confirm that both reflections respond to photoexcitation in the manner expected from these considerations. The fundamental reflection exhibits a shift in peak position with little change in intensity, whereas the superlattice reflection shows a loss of intensity with little change in peak position. These observations establish that both the lattice and charge order respond to photoexcitation and motivate a direct, time-resolved comparison of their dynamics, which we discuss next (Fig. 2).

## Femtosecond-to-nanosecond lattice and charge-order dynamics

All measurements were performed at room temperature. Figures 2a–2c show the femtosecond-to-picosecond dynamics measured in XFEL experiments at excitation fluences of 3.7 mJ $cm^{-2}$ (X-ray diffraction) and 3.2 mJ $cm^{-2}$ (SHG). The photoinduced X-ray-diffraction responses reported here, including the coherent oscillation discussed below, scale linearly in amplitude with pump fluence over the investigated range, without any accompanying change in their dynamics. By contrast, the *ab*-plane SHG intensity change saturates above ~3 mJ $cm^{-2}$ (Supplementary Note 4 and Supplementary Figs. 6 and 7). The (0 0 9) fundamental reflection exhibits no resolvable peak-position shift within the first few picoseconds after photoexcitation. A clear shift develops only on the extended, tens-of-picosecond timescale, reaching its maximum displacement at approximately 15 ps before partially recovering (Fig. 2a; Supplementary Fig. 4). This delayed rise is consistent with a photoinduced strain wave launched at the excited film surface and propagating as an acoustic phonon through the ~100-nm film thickness (Methods) toward the substrate interface. The resulting transit-time estimate of the strain velocity, $V_s \approx 100$ nm/15 ps $\approx 6.7$ nm ps$^{-1}$, agrees well with the *c*-axis sound velocity of $V_s = 5.88$ nm ps$^{-1}$, independently measured via coherent acoustic-phonon oscillations in bulk $LuFe_2O_4$[42]. By contrast, both the (1/3 1/3 14.5) superlattice reflection (Fig. 2b) and the SHG intensity (Fig. 2c) change immediately after photoexcitation, collapsing within ~100 fs. For the superlattice reflection, this timescale is obtained after separating the coherent oscillation discussed below (Fig. 3a). Thus, both responses occur well before the fundamental reflection begins to shift. The superlattice reflection continues to decay gradually over the following tens of picoseconds, with a temporal evolution that does not follow the rise-and-partial-recovery shape of the lattice response. By contrast, the SHG intensity settles into an essentially constant plateau following its initial collapse, consistent with the persistently suppressed in-plane SHG response reported for bulk $LuFe_2O_4$ over the longer, ~200-ps time window accessible in that study[22]. Because our SHG measurement specifically probes the in-plane (*ab*-plane, $d_{11}$) component of the polarization (Methods), its immediate collapse reflects the partial melting of the same in-plane charge order, $\eta$, tracked by the superlattice reflection, corresponding to the loss of order within each W-layer sheet, rather than a loss of the polarization as a whole.

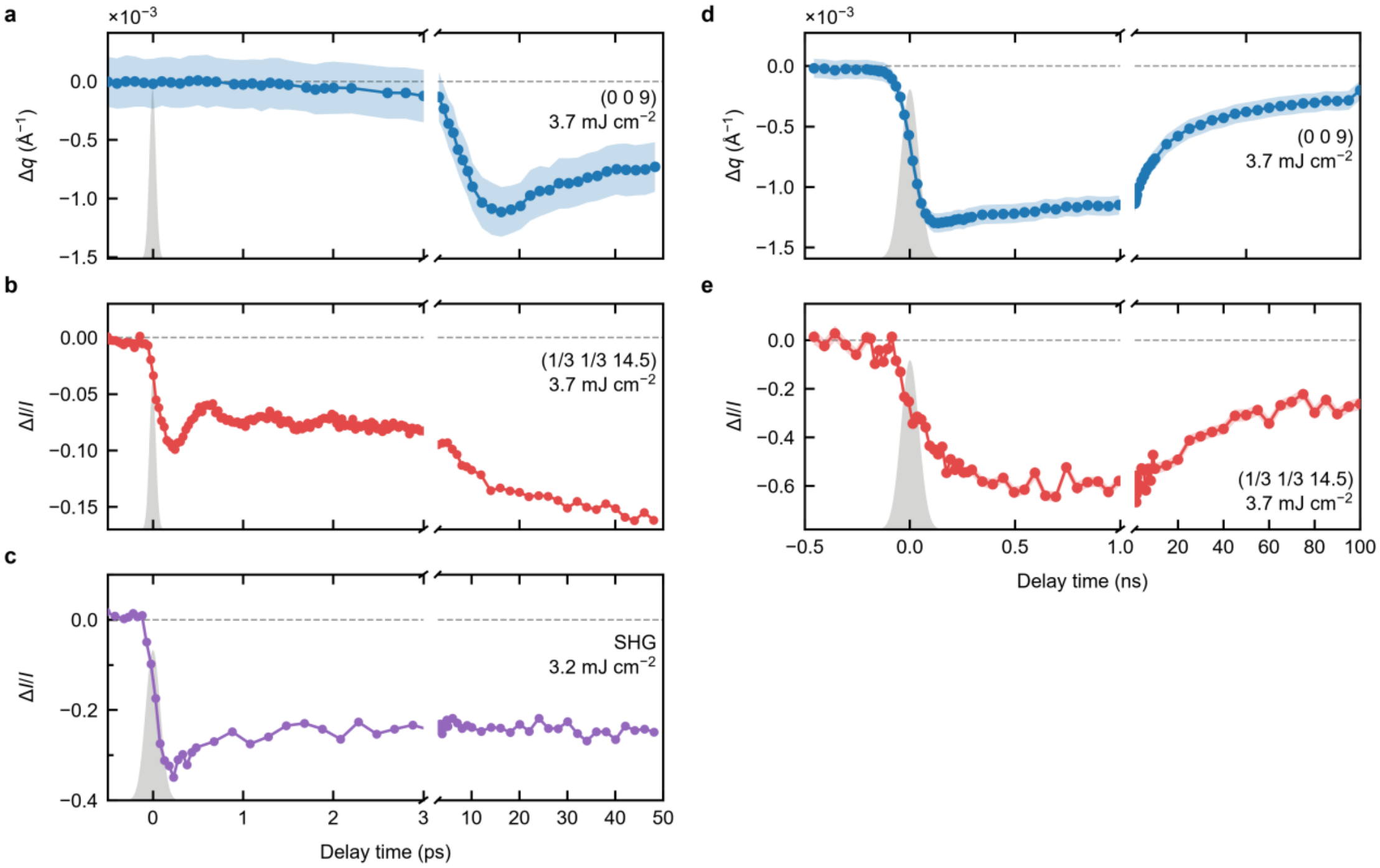

**Fig. 2 | Femtosecond-to-nanosecond dynamics of the lattice, charge order, and polarization after photoexcitation.** **a** Peak-position shift, $\Delta q$, of the (0 0 9) fundamental reflection versus pump–probe delay from −0.5 to 50 ps (with a break in the delay-time axis between 3 and 10 ps), measured using XFEL radiation at an excitation fluence of 3.7 mJ $cm^{-2}$. The grey shaded curve near zero delay shows the ~30-fs XFEL instrument response function, and the shaded band indicates the standard error of the Gaussian fit. **b** Fractional intensity change, $\Delta I/I$, of the (1/3 1/3 14.5) charge-order superlattice reflection over the same delay range as in **a**, measured using XFEL experiments at the same excitation fluence. The grey shaded curve shows the instrument response function. **c** Fractional SHG intensity change, $\Delta I/I$, over the same delay range as in **a**, measured at an excitation fluence of 3.2 mJ $cm^{-2}$. The grey shaded curve shows the ~100-fs instrument response function of the SHG measurement. **d** $\Delta q$ of the (0 0 9) fundamental reflection versus pump–probe delay from −0.5 to 100 ns (with a break in the delay-time axis between 1 and 10 ns), measured using SR at the same excitation fluence as in **a**. The grey shaded curve near zero delay shows the ~100-ps SR instrument response function, and the shaded band indicates the standard error of the Gaussian fit. **e** $\Delta I/I$ of the (1/3 1/3 14.5) charge-order superlattice reflection over the same delay range as in **d**, measured using SR at the same fluence as in a. The grey shaded curve shows the instrument response function, and the shaded band indicates the standard error of the Gaussian fit.

Figures 2d and 2e extend this comparison to the nanosecond regime using SR data acquired at the same X-ray diffraction fluence (3.7 mJ cm$^{-2}$; the full set of fit parameters for both reflections is shown in Supplementary Fig. 5). The ~100-ps instrument response of this measurement smears out the fast rise already resolved by the XFEL in Figs. 2a and 2b. On this timescale, the fundamental-reflection response shown in Fig. 2a has already entered the relaxation regime: $\Delta q$ reaches its instrument-broadened extremum within the first ~200 ps and then recovers gradually and continuously over the remainder of the 100 ns measurement window (Fig. 2d). By contrast, the gradual decay of the superlattice reflection seen in Fig. 2b continues for several hundred more picoseconds (Fig. 2e), reaching its maximum suppression on a timescale of ~1-ns. It then turns over into a slow recovery that extends out to 100 ns. Together, these observations show that the charge-order and lattice responses evolve on fundamentally different timescales that are not correlated with one another.

## Origin of the 1.4-THz coherent oscillation

To isolate the oscillatory component from the overall non-oscillatory decay of the charge order, we subtract a smooth background fit from the measured $\Delta I/I$ trace of the superlattice reflection (Fig. 3a). The resulting residual reveals a clear damped coherent oscillation, which is described well by a damped-sinusoid fit (Methods), yielding a period of $T = 715.9 \pm 13.2$ fs (frequency $f = 1.397$ THz), decay time of $\tau = 411.8 \pm 29.3$ fs, and phase of $\varphi = 26.6 \pm 4.6°$. The Fourier transform of the oscillatory residual (Fig. 3b) further corroborates this assignment, showing that its spectral weight is dominated by a single, well-defined frequency of ~1.4 THz. This decomposition also explains why the measured $\Delta I/I$ in Fig. 2b appears to fall as gradually as the SHG signal (Fig. 2c), despite the finer time resolution of the XFEL measurement: the ~0.3-ps descent to the first minimum results from the superposition of an abrupt collapse of the background within the XFEL instrument response and the positive first half-cycle of the coherent oscillation (Fig. 3a).

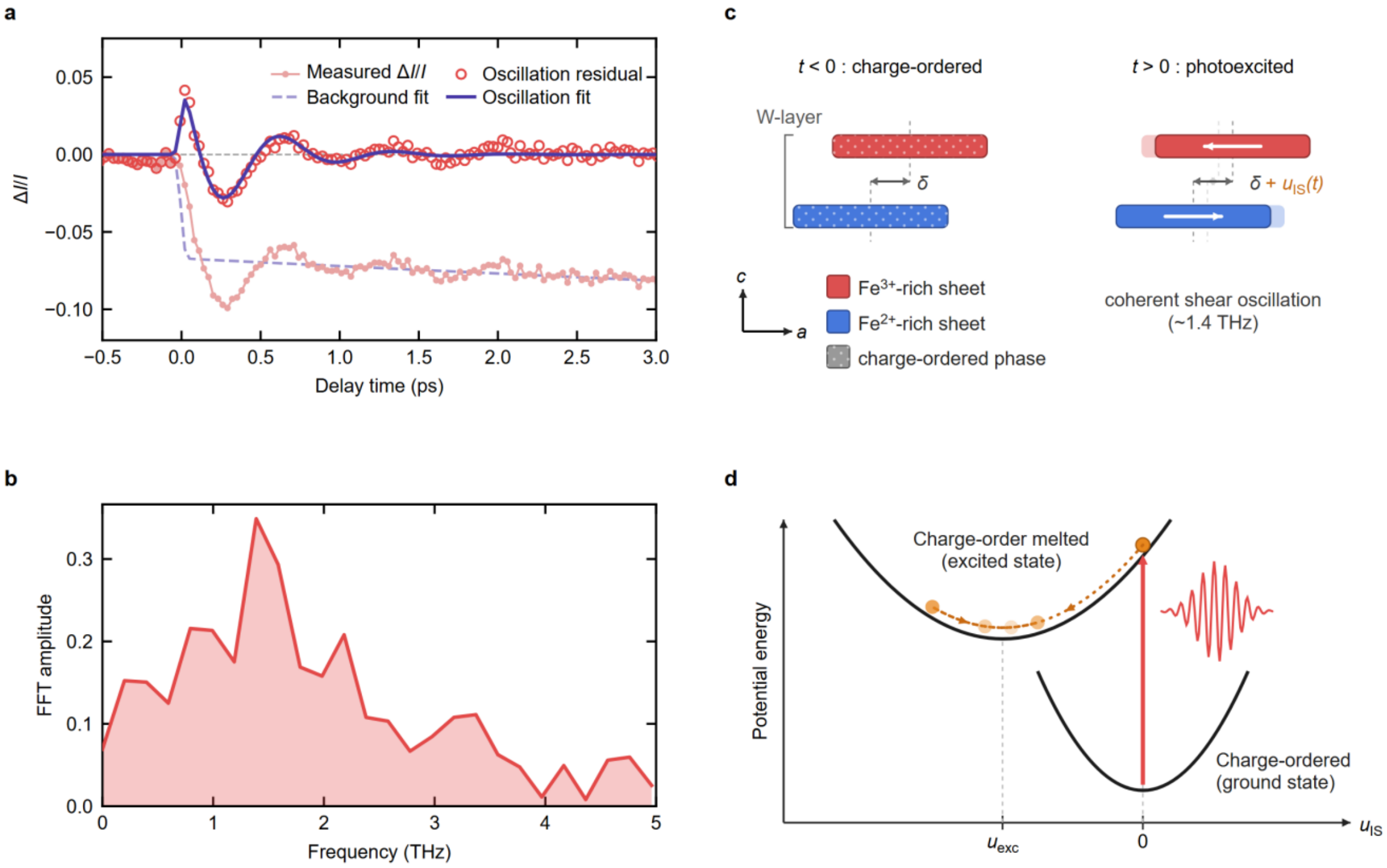

**Fig. 3 | Origin of the ~1.4-THz coherent oscillation in the charge-order superlattice reflection.** **a** Oscillation analysis of the (1/3 1/3 14.5) superlattice reflection. The measured $\Delta I/I$ trace (pink circles) is fitted using a combined background-plus-oscillation model. Subtracting the fitted background (dashed lavender line) from the measured trace yields the oscillation residual (red open circles), which is described well by a damped-sinusoid fit (navy line). **b** Fourier transform of the oscillation residual in **a**, showing a dominant frequency of ~1.4 THz. **c** Real-space schematic of the coherent oscillation. Before photoexcitation ($t < 0$), the $Fe^{3+}$-rich sheet (red) and $Fe^{2+}$-rich sheet (blue) of a W layer are separated by the static charge-ordered registration shift, $\delta$. After photoexcitation ($t > 0$), the sheets execute a coherent anti-phase shear oscillation at ~1.4 THz about the melted registration, with an instantaneous separation of $\delta + u_{IS}(t)$. **d** DECP potential-energy diagram plotted against the shear displacement, $u_{IS}$, measured from the charge-ordered registration, $\delta$. Photoexcitation (red pulse) abruptly suppresses the charge order, shifting the system vertically from the charge-ordered ground-state potential, with its minimum at $u_{IS} = 0$, onto the charge-order-melted excited-state potential, whose minimum is at a different coordinate, $u_{exc}$. The resulting displacement between the instantaneous position ($u_{IS} = 0$) and the new equilibrium ($u_{exc}$) launches a coherent damped oscillation (orange trajectory) about $u_{exc}$.

Acoustic-branch lattice deformations cannot account for the ~1.4-THz oscillation. Both the longitudinal strain wave resolved in Fig. 2a and a macroscopic shear strain permitted by the monoclinic ($Cm$) symmetry of the charge-ordered lattice[25] are $q \rightarrow 0$ degrees of freedom, whose frequencies, for the relevant sound velocities and film thickness, lie in the gigahertz range. The observed ~1.4-THz frequency instead lies close to the interlayer shear modes reported across layered van der Waals materials, which generally occur below the ~100 $cm^{-1}$ boundary separating them from intralayer bonding modes[43]. Examples include bulk graphite (~43 $cm^{-1}$, ~1.29 THz)[44] and $MoS_2$ (~32 $cm^{-1}$, ~0.96 THz)[45]. This frequency correspondence suggests an optical-phonon-like shear motion within the W layer, involving coherent, time-dependent, anti-phase displacements of the $Fe^{2+}$-rich and $Fe^{3+}$-rich sheets away from their static, charge-ordered registration, $\delta$. We denote this displacement as $u_{IS}(t)$ (Fig. 3c). Here, $\eta$ represents the scalar amplitude of the $Fe^{2+}/Fe^{3+}$ charge-density modulation, rather than a displacement, whereas $u_{IS}(t)$ describes the physical relative displacement of the two sheets measured from $\delta$. Thus, $u_{IS} = 0$ before photoexcitation, and the instantaneous registration is $\delta + u_{IS}(t)$. The structure factor of the (1/3 1/3 14.5) reflection alone cannot distinguish this in-plane, shear-type displacement from an out-of-plane, breathing-type displacement; its large $l$ index makes it intrinsically more sensitive to the latter. The (0 0 9) fundamental reflection resolves this ambiguity. Because $h = k = 0$, it is insensitive to in-plane displacements, whereas its $l = 9$ index makes it appreciably sensitive to breathing-type motion of the Fe sheets along the $c$ axis. No resolvable oscillation or change in peak intensity or width was observed in this reflection over the same time window (Fig. 2a; Supplementary Note 3 and Supplementary Fig. 4). This excludes breathing-type motion of comparable amplitude and identifies in-plane shear as the oscillating coordinate. In-plane shear is also the coordinate naturally coupled to the charge order. It changes the relative in-plane registration of the two sheets, a coordinate whose charge-ordered equilibrium value is $\delta$. This registration both defines the charge order and determines the structure factor of the (1/3 1/3 $L$+1/2) superlattice reflection, so that $u_{IS}$ is structurally slaved to $\eta$. By contrast, an out-of-plane displacement would modify only the interlayer spacing. Consistent with the coupling of this shear mode to the charge order, terahertz spectroscopy of bulk $LuFe_2O_4$ has reported a collective charge-density excitation at a similar frequency (0.85–1.15 THz, temperature-dependent)[46].

We describe this coupling using a Landau-type free-energy expansion, $F = ½a\eta^2 + ½Ku_{IS}^2 + g(\eta_0 - \eta)u_{IS}$, where $\eta_0$ is the charge-ordered value of $\eta$, $a$ and $K$ are the phenomenological restoring-force coefficients for $\eta$ and $u_{IS}$, respectively, and $g$ is the bilinear coupling constant between $u_{IS}$ and the photoinduced change in $\eta$. Within the standard framework of displacive excitation of coherent phonons (DECP)[47], $u_{IS} = 0$ represents the equilibrium position of the charge-ordered state. The abrupt photoinduced collapse of $\eta$ shifts the equilibrium position of $u_{IS}$ to a new excited-state value, $u_{exc} = -g(\eta_0 - \eta)/K$, thereby launching a coherent oscillation about $u_{exc}$ (Fig. 3d). Neither electronic contribution to the superlattice intensity exhibits oscillatory dynamics on this timescale. The in-plane charge order, $\eta$, collapses within the instrument response and, apart from a partial recovery within ~1 ps, remains essentially constant thereafter, as indicated by the SHG signal (Fig. 2c). By contrast, the subsequent loss of charge correlation between the two sheets proceeds gradually, over tens of picoseconds to nanoseconds (Figs. 2b and 2e). The oscillation observed in the (1/3 1/3 14.5) reflection therefore reflects $u_{IS}(t)$ alone, without any accompanying oscillation of $\eta$. A comparable separation of charge-order and lattice dynamics was observed using resonant X-ray diffraction in a charge- and orbitally ordered manganite, where a coherent lattice mode, launched by the photoinduced suppression of charge order, modulated the lattice without appreciably modulating the charge order itself[48].

A defining signature of the DECP mechanism is as follows: because the system starts at rest at its original equilibrium position rather than receiving an impulsive velocity kick, as in impulsive stimulated Raman scattering[49], the resulting oscillation follows a cosine rather than a sine time dependence[47]. The phase obtained from fitting the oscillation residual, $\varphi = 26.6 \pm 4.6°$ (Methods), lies close to the cosine limit ($\varphi = 0°$) and well away from the sine limit expected for an impulsively driven mode ($\varphi = 90°$), providing independent support for the displacive assignment.

## Discussion

Figure 4 summarizes the femtosecond-to-nanosecond hierarchy established in Figs. 2 and 3 in a single real-space picture, following the same film cross-section from the photoexcited surface to the substrate interface at four representative delays.

Before photoexcitation (Fig. 4a), each W layer hosts a well-ordered charge pattern, with the $Fe^{3+}$-rich and $Fe^{2+}$-rich sheets separated by the static registration shift $\delta$, while the film remains unstrained. The resulting polarization is tilted away from the $c$ axis within the $ac$ plane, as established for the charge-ordered ground state[25].

Photoexcitation triggers the electronic and lattice pathways simultaneously; however, their evolution is already markedly different within this time window (Fig. 4b). The in-plane charge order, $\eta$, has already undergone an abrupt suppression, indicating that the fast electronic response is essentially complete, while the intra-W-layer sheets are executing a coherent shear oscillation, $u_{IS}(t)$, about their new excited-state equilibrium (Figs. 2b, 2c, 3c, and 3d). However, SHG and the superlattice reflection are not equally sensitive to this oscillation. The structure factor of the superlattice reflection is directly sensitive to the real-space positions of the $Fe^{2+}/Fe^{3+}$ sublattices and therefore registers the purely ionic displacement $u_{IS}(t)$, even though $\eta$ itself does not oscillate. SHG, in contrast, couples predominantly to the valence-ordering pattern, $\eta$, consistent with the established correlation between SHG intensity and charge-order correlation length in this compound[25], and is comparatively insensitive to $u_{IS}(t)$ alone. This asymmetry indicates that the polarization response originates from the electronic valence-ordering degree of freedom rather than from the ionic displacement. Because this partial in-plane melting reduces the in-plane component responsible for the polarization tilt while leaving the interlayer valence imbalance that determines its *c*-axis component unchanged, we infer that the polarization vector rotates towards the *c* axis while its magnitude remains largely unchanged. By contrast, the strain wave has only just been launched at the excited surface and has barely begun to propagate through the film.

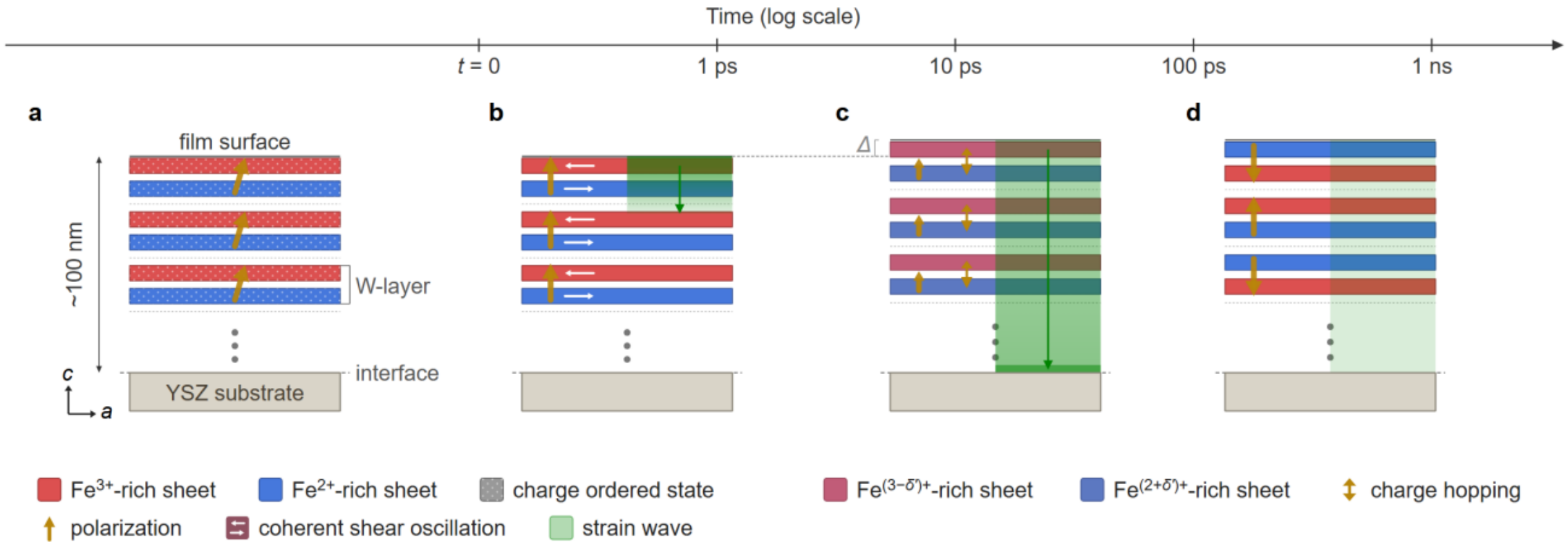

**Fig. 4 | Real-space schematic of the femtosecond-to-nanosecond hierarchy in photoexcited $YbFe_2O_4$.** The four panels are arranged along a common logarithmically spaced time axis spanning $t = 0$ to ~1 ns and depict the same film cross-section, from the photoexcited surface to the substrate interface, at the indicated delays. The extent of charge-order melting is exaggerated for clarity. **a** Before photoexcitation ($t < 0$), each W layer (bracket) comprises an $Fe^{3+}$-rich sheet (red) and an $Fe^{2+}$-rich sheet (blue) in the charge-ordered state (dotted fill), separated by the static registration shift, $\delta$. The resulting polarization (gold arrow) is tilted away from the $c$ axis. The film (~100 nm thick) is unstrained. **b** Within ~1 ps, the in-plane charge order has been suppressed (solid fill) and the sheets execute a coherent anti-phase shear oscillation, $u_{IS}(t)$ (white arrows). The inferred polarization has rotated towards the $c$ axis (rotated gold arrow) while retaining a comparable magnitude. The strain wave (green shading) has only just been launched at the photoexcited film surface. **c** By ~15 ps, the strain wave has traversed the full film thickness (green shading spans the film), and the film surface has displaced from its initial position (grey dashed line, level with the surface in **b**; $\Delta$, exaggerated for clarity) as the lattice elongates along $c$. The continuing decay of the superlattice reflection is consistent with polaron-like charge hopping (double arrows) between $Fe^{(3-\delta')+}$-rich (pink) and $Fe^{(2+\delta')+}$-rich (blue) sheets. This progressively randomizes, from one W layer to the next, which sheet is $Fe^{3+}$-rich, and the inferred polarization (gold arrow) decreases. **d** By ~1 ns, the correlation between $Fe^{3+}$-rich and $Fe^{2+}$-rich sheets has become randomized from one W layer to the next (disordered arrangement of red and blue), while each sheet retains its local valence contrast. The resulting local dipoles (gold arrows) point in varied directions, suppressing the macroscopic polarization through orientational cancellation rather than the disappearance of local dipoles. The lattice strain (green shading) has diffused broadly across the film.

By ~15 ps, the strain wave has traversed the full film thickness and reached the substrate interface, while the lattice distortion has reached its maximum, corresponding to a *c*-axis elongation of $\Delta c/c \approx +0.05\%$ ($\Delta c \approx +0.012$ Å), before turning over into relaxation (Figs. 2a, 2d, and 4c). The charge order, however, has not yet completed its melting process. Over the same tens-of-picosecond window, while the in-plane SHG signal remains on its plateau, the superlattice reflection continues to decay (Figs. 2b and 2c), and this decay extends into the nanosecond scale (Fig. 2e). This continued decay must therefore involve a degree of freedom to which in-plane SHG is insensitive: the progressive randomization, from one W layer to the next, of which sheet is $Fe^{3+}$-rich, consistent with polaron-like charge hopping between the two sheets of each W layer. Correspondingly, the inferred *c*-axis component of the polarization continues to decrease.

Thus, charge-order melting continues independently on a longer intrinsic timescale, well beyond the point at which the lattice distortion has already reached its maximum.

By ~1 ns, the superlattice reflection has reached its maximum suppression (Fig. 2e), indicating that the periodic charge correlation between the $Fe^{3+}$-rich and $Fe^{2+}$-rich sheets has been largely lost. The superlattice intensity alone cannot distinguish a disordered arrangement from a genuinely homogeneous $Fe^{2.5+}$ state, but we consider the disordered picture more likely. In this scenario, the choice of which sheet is $Fe^{3+}$-rich becomes randomized from one W layer to the next, while each sheet retains its local valence contrast (Fig. 4d). This interpretation is consistent with the equilibrium high-temperature phase of the same compound, in which the local $Fe^{2+}/Fe^{3+}$ ordering pattern remains essentially unchanged, while its correlation along $c$ becomes randomized. This suppresses the coherent macroscopic polarization through cancellation rather than erasure of the local charge order[25], providing a direct equilibrium analogue of the decorrelation mechanism proposed here. Accordingly, each W layer is inferred to retain a local dipole oriented along the c axis, with a magnitude comparable to that in the charge-ordered state and a direction determined by which sheet is $Fe^{3+}$-rich. The macroscopic polarization is therefore suppressed through orientational cancellation across layers rather than through the disappearance of local dipoles. Definitively discriminating this disordered arrangement from a genuinely homogeneous $Fe^{2.5+}$ state requires a probe with direct sensitivity to local valence, such as X-ray absorption spectroscopy or resonant X-ray scattering at the Fe K edge. Complementarily, femtosecond diffuse X-ray scattering, which captures short-range correlations averaged out in Bragg diffraction[50], could test whether the lost superlattice intensity is redistributed into diffuse scattering rather than eliminated. These measurements are left for future work. Meanwhile, the lattice strain has already passed its maximum and diffused into a spatially extended, relaxing distortion.

Figure 4 shows the central result of this study: the lattice distortion reaches its maximum and begins to relax within ~15 ps, more than an order of magnitude before the charge order reaches its maximum suppression at ~1 ns. Because the electronic pathway continues to evolve on its own timescale, well after the lattice distortion has begun to relax, the lattice cannot rate-limit charge-order melting. Instead, the polarization response of this electronic ferroelectric is set by the electronic system itself, with the lattice following only on longer timescales.

More broadly, these results show that an electronic ferroelectric can circumvent the fundamental speed limit that constrains conventional displacive ferroelectrics, in which polarization is itself an ionic phonon coordinate and therefore cannot evolve faster than the lattice dynamics that define it, even when photoexcited carriers transiently reduce its magnitude[8–15]. This behavior contrasts with photoinduced electronic transitions whose completion is paced by the propagation of a lattice strain wave, as recently demonstrated for the Mott insulator-to-metal transition in $V_2O_3$, where the transition front advances only in the wake of a photoinduced acoustic strain wave launched at the excited surface[51]. In $YbFe_2O_4$ by contrast, charge-order melting reaches its maximum extent on its own ~1-ns timescale, independently of the acoustic strain wave that propagates through the film. Because polarization in $YbFe_2O_4$ originates from the arrangement of $Fe^{2+}$ and $Fe^{3+}$ valence states, its initial ultrafast response is set by the electronic system, through charge-order melting and the coherent shear motion it launches, rather than by ionic inertia. Thus, the initial polarization dynamics of electronic ferroelectrics are electronically driven: charge-order melting governs the initial polarization response, while lattice dynamics follow on distinct, hierarchical timescales. This time-domain separation, established directly here for $YbFe_2O_4$, provides a template for identifying and exploiting electronically driven polarization dynamics across the broader family of electronic ferroelectrics. This family encompasses not only rare-earth iron oxides but also organic charge-transfer salts, in which polarization likewise arises from electronic charge order rather than ionic displacement[17–19] and photoinduced charge-order melting has also been inferred to outpace the accompanying molecular rearrangements[52].

## Methods

**Sample preparation and characterization.** The epitaxial $YbFe_2O_4$ thin film was grown on a (111)-oriented YSZ single-crystal substrate by reactive radio-frequency magnetron sputtering, following the procedure established for single-domain $YbFe_2O_4$ films on this substrate[35]. Metallic Fe and $Yb_2O_3$ targets were sputtered simultaneously under an Ar/$O_2$ atmosphere, with flow rates of 6.5 and 0.085 sccm, respectively, and radio-frequency powers of 28 W for Fe and 30 W for $Yb_2O_3$. The HCl-cleaned substrate was annealed in vacuum at 900 °C for 10 min. An initial layer was then deposited at 900 °C for 3 min, followed by the main growth at 1150 °C for 120 min under an oxygen partial pressure of ~$1 \times 10^{-9}$ Torr. The resulting film was ~100 nm thick, with an Fe/Yb atomic ratio of 1.94, as determined via X-ray fluorescence. The film crystallizes in the W-layer structure, with lattice parameters $a_h = b_h = 3.44$ Å, $c_h = 25.11$ Å, $\alpha = \beta = 90°$, and $\gamma = 120°$ (hexagonal setting; a trigonal metric within experimental resolution). These parameters were determined by applying a least-squares fit to the positions of multiple reflections measured via static synchrotron X-ray diffraction at room temperature, within the charge-ordered phase, at beamline BL-4C of the KEK Photon Factory. The lattice parameters and reflection indices are expressed in the hexagonal setting (subscript h), with the $c$ axis denoting the hexagonal stacking axis normal to the film. The in-plane axes, $a$ and $b$, refer to the monoclinic ($Cm$) cell, with $b$ parallel and $a$ perpendicular to $a_h$. The film is oriented with its $c$ axis perpendicular to the substrate surface, while its in-plane $a$ and $b$ axes are aligned with the YSZ $[11\bar{2}]$ and $[1\bar{1}0]$ directions, respectively[36]. Static $\theta$–$2\theta$ and azimuthal X-ray diffraction scans, together with the temperature dependence of the charge-order superlattice reflection, are shown in Supplementary Note 1 (Supplementary Figs. 1 and 2).

**Time-resolved X-ray diffraction at SACLA.** Femtosecond time-resolved XRD measurements were performed at beamline BL3 of the SACLA XFEL[38,39] using 10-keV X-ray pulses detected with a multiport charge-coupled device (MPCCD) detector. The (0 0 9) diffraction profile was recorded using a coupled $\theta$–$2\theta$ scan, whereas the (1/3 1/3 $L$+1/2) superlattice reflection was monitored at a fixed diffractometer angle using the region-of-interest intensity on the detector. The sample was photoexcited using 30-fs pump pulses at a photon energy of 1.55 eV (800 nm)[22,36,53] generated by a Ti:sapphire regenerative amplifier laser system and incident on the sample at an angle of 1° relative to the X-ray beam. The pump laser operated at 30 Hz, half the 60-Hz XFEL repetition rate, resulting in alternating pump-on and pump-off shots. The photoinduced change were determined by comparing these two sets of measurements. The XFEL and pump-beam focal spot sizes at the sample were ~50 (vertical) × 50 (horizontal) $\mu m^2$ and ~500 (vertical) × 500 (horizontal) $\mu m^2$ (full width at half maximum (FWHM)), respectively. The XFEL pulse duration was below 10 fs (FWHM)[39]. The arrival-time jitter between the XFEL and optical laser was actively suppressed to ~50 fs using a feedback-stabilized laser-XFEL synchronization system[54] and further corrected on a shot-by-shot basis using a spatial-encoding arrival-timing monitor, achieving a residual timing accuracy of ~7 fs (r.m.s.)[55]. The overall instrument response was therefore limited by the 30-fs pump-pulse duration.

**Time-resolved X-ray diffraction at PF-AR.** Measurements extending into the nanosecond timescale were performed at synchrotron beamline AR-NW14A of the PF-AR[40,41], using 15-keV X-ray pulses (~100-ps pulse duration, FWHM) detected with an EIGER2 X-1M pixel detector. The (0 0 9) and (1/3 1/3 $L$+1/2) diffraction profiles were recorded using rocking ($\omega$) scans, with the $2\theta$ diffraction angle and, hence, the momentum transfer, determined from the pixel positions on the detector. The resulting profiles are equivalent to those obtained from $\theta$–$2\theta$ scans. The sample was photoexcited using the same 1.55-eV excitation scheme described above, but with a pump duration of 100 fs and an incidence angle of ~15° with respect to the X-ray beam. The pump laser operated at a repetition rate of 945 Hz. Pump-on and pump-off signals were acquired using the double-gating mode of the EIGER2 detector, in which the two counters of each pixel were gated alternately on two consecutive X-ray pulses, with and without the preceding pump pulse[41]. The X-ray and pump-beam focal spot sizes at the sample were ~300 (vertical) × 450 (horizontal) $\mu m^2$ and ~1500 (vertical) × 800 (horizontal) $\mu m^2$ (FWHM), respectively. Because the total timing jitter between the X-ray and laser pulses is smaller than the ~100-ps X-ray pulse duration[40], the overall instrument response at PF-AR beamline NW14A is limited by the X-ray pulse duration of ~100 ps.

**Peak-position and intensity analysis.** At each pump–probe delay, the (0 0 9) and (1/3 1/3 $L$+1/2) diffraction profiles were fitted with Gaussian functions to extract the peak positions and peak intensities, as illustrated by the before-and-after profiles in Figs. 1d and 1e. The resulting $\Delta q(\mathrm{t})$ and $\Delta I/I(\mathrm{t})$ traces are shown in Figs. 2a and 2d and Fig. 2e, respectively. An exception is the SACLA measurement of the (1/3 1/3 14.5) superlattice reflection (Fig. 2b), for which the diffraction angle was fixed and the raw region-of-interest intensity on the two-dimensional detector was tracked directly as a function of pump-probe delay, without fitting a diffraction profile.

**Time-resolved SHG.** Time-resolved SHG measurements were performed using the same optical scheme and 1-kHz repetition rate as described in ref. 22. The output of a regeneratively amplified, mode-locked Ti:sapphire laser (central wavelength of 800 nm, corresponding to 1.55 eV) was split into a 100-fs pump pulse (as described above) and a probe pulse, whose wavelength was shifted to ~1300 nm using an optical parametric amplifier. The pump and probe polarizations were both aligned parallel to the $a$ axis of the film, corresponding to the $ab$-plane $d_{11}$-component configuration used in a previous study[22] (Fig. 3a therein). The pump- and probe-beam focal spot sizes at the sample were ~300 (vertical) × 300 (horizontal) $\mu m^2$ and ~100 (vertical) × 100 (horizontal) $\mu m^2$, respectively. The SHG signal generated by the probe pulse (~650 nm) was isolated from the fundamental probe light using a high-pass filter and grating spectrometer and detected with a photomultiplier tube. Accordingly, the instrument response of these measurements was limited by the 100-fs pump-pulse duration.

**Coherent-oscillation analysis.** The measured $\Delta I/I$ trace of the (1/3 1/3 14.5) superlattice reflection was fitted using a combined background-plus-oscillation model convolved with a Gaussian instrument response function of ~30-fs FWHM, corresponding to the SACLA instrument response derived above. The model comprised a non-oscillatory background, $A_{\mathrm{bg}}[1 - \exp(-t/\tau_{\mathrm{bg}})] + \mathrm{const.}$, describing the overall rise of charge-order melting, and a damped sinusoid, $A \cdot \exp(-t/\tau) \cdot \cos(2\pi \mathrm{t}/T + \varphi)$, describing the oscillatory part. The residual oscillations were obtained by subtracting the fitted background from the measured trace (Fig. 3a). Uncertainties in the fit parameters reported in the main text correspond to the statistical standard errors returned by the nonlinear least-squares fit.

## Data Availability

The data supporting the findings of this study are available from the corresponding authors upon reasonable request.

## Code Availability

No custom code central to the conclusions of this study was used. The data were analyzed using standard nonlinear curve-fitting functions implemented in commercially available software. The fitting models are described in the Methods section.

## Acknowledgements

XFEL experiments were performed at SACLA with the approval of the Japan Synchrotron Radiation Research Institute (JASRI) (Proposal Nos. 2025A8023 and 2025B8046). This study was also approved by the Photon Factory Program Advisory Committee (2023PF-G003, 2024G056, and 2025G115). We thank A. Owaka and A. Nakamaru for their assistance with the measurements; Y. Nakamura, H. Kishida, H. Itoh, and T. Katayama for their assistance with the experiments and data analysis; and R. Nishimura for data-acquisition support at PF-AR. We also thank S. Koshihara for fruitful discussions.

## Author Contributions

R.F. and Y.O. conceived and designed the study. M.N., Y.F., H.F., and T.F. prepared the samples. R.F., L.T.M.N., Y.F., T.I., K.F., S.N., T.O., N.K., Y.K., T.T., M.Y., T.F., and Y.O. performed the XFEL experiments. R.F., L.T.M.N., M.N., Y.F., H.F., A.S., A.A., S.N., H.N., T.F., and Y.O. performed the SR experiments. T.I., A.S., X.W., and Y.O. performed the time-resolved second-harmonic-generation experiments. R.F., L.T.M.N., and A.A. analyzed the data. R.K., S.A., and N.I. supervised the experiments. R.F. and Y.O. supervised the overall study. R.F. wrote the manuscript. All the authors discussed the results and commented on the manuscript.

## Funding

This work was partly supported by JSPS KAKENHI, Grants No. JP21K03457 (to R.F.), No. JP26K03216 (to R.F.), No. JP23H01463 (to N.K.), No. JP23K26157 (to N.K.), and No. JP21H04974 (to S.A.).

## Competing Interests

The authors declare no competing interests.

# Supplementary Information

## Electronically driven ultrafast polarization in charge-ordered ferroelectric $YbFe_2O_4$

R. Fukaya[1,2*], L. T. M. Nguyen[2,3], M. Nasu[4], Y. Fujii[4], H. Fujinaga[4], T. Ishikawa[5], A. Sugisawa[5], X. Wang[5], K. Fujiwara[6], A. Asghar[2], S. Nozawa[1,2], H. Nakao[1,2], T. Osaka[7], N. Kida[7,8], Y. Kubota[7,9], T. Togashi[7,8], M. Yabashi[7,8], R. Kumai[1,2], S. Adachi[10], T. Fujii[4], N. Ikeda[11], Y. Okimoto[5*]

[1]Institute of Materials Structure Science, High Energy Accelerator Research Organization (KEK), 1-1 Oho, Tsukuba, Ibaraki 305-0801, Japan

[2]Department of Materials Structure Science, The Graduate University for Advanced Studies (SOKENDAI), 1-1 Oho, Tsukuba, Ibaraki 305-0801, Japan

[3]Department of Engineering Physics, Ho Chi Minh City University of Technology and Engineering, 01 Vo Van Ngan, Thu Duc, Ho Chi Minh City, Vietnam

[4]Department of Applied Chemistry, Okayama University, 3-1-1 Tsushimanaka, Okayama 700-8530, Japan

[5]Department of Chemistry, Institute of Science Tokyo, 2-12-1 Meguro, Tokyo 152-8551, Japan

[6]National Institutes for Quantum and Radiological Science and Technology (QST), 1-1-1 Kouto, Sayo, Hyogo 679-5148, Japan

[7]RIKEN SPring-8 Center, 1-1-1 Kouto, Sayo-cho, Sayo-gun, Hyogo 679-5148, Japan

[8]Japan Synchrotron Radiation Research Institute (JASRI), 1-1-1 Kouto, Sayo-cho, Sayo-gun, Hyogo 679-5198, Japan

[9]Institute for Solid State Physics, The University of Tokyo, 5-1-5 Kashiwanoha, Kashiwa, Chiba 277-8581, Japan

[10]High Energy Accelerator Research Organization (KEK), 1-1 Oho, Tsukuba, Ibaraki 305-0801, Japan

[11]Graduate School of Natural Science and Technology, Okayama University, Okayama 700-8530, Japan

*Corresponding authors; e-mail addresses: ryo.fukaya@kek.jp (R.F.); okimoto@chem.sci.isct.ac.jp (Y.O.)

# Contents

# Supplementary Note 1 — Sample fabrication and static structural characterization of the $YbFe_2O_4$film

**Sample fabrication.** The epitaxial $YbFe_2O_4$ film studied here was grown on a (111)-oriented yttria-stabilized zirconia (YSZ) single-crystal substrate by reactive radio-frequency magnetron sputtering, following the process established for single-domain $YbFe_2O_4$ films on this substrate[1]. Two cathodes carrying a metallic Fe target and an $Yb_2O_3$ target were used, and the film was grown by simultaneous sputtering from both targets under an $Ar/O_2$ atmosphere. The HCl-cleaned substrate was annealed in vacuum (base pressure $8.5 \times 10^{-6}$ Pa) at 900 °C for 10 min; an initial layer was then deposited at 900 °C for 3 min, followed by the main growth at 1150 °C for 120 min. The radio-frequency powers were 28 W (Fe) and 30 W ($Yb_2O_3$), with Ar and $O_2$ flow rates of 6.5 and 0.085 sccm; the oxygen partial pressure during the main growth, monitored with a quadrupole mass spectrometer, was ~$1.05 \times 10^{-9}$ Torr. The film is ~100 nm thick, with an Fe/Yb atomic ratio of 1.94 by X-ray fluorescence, close to the stoichiometric value of 2.

**Structural characterization.** A $\theta$–$2\theta$ scan (Cu Kα; Supplementary Fig. 1a) shows only the $(0\ 0\ 3n)$ reflections of $YbFe_2O_4$, confirming a (0001)-oriented, *c*-axis-textured film; the weak additional reflections are consistent with the minor magnetite ($Fe_3O_4$) and hexagonal $YbFeO_3$ secondary phases commonly present in these films[1]. An azimuthal ($\varphi$) scan of the $YbFe_2O_4$ (104) reflection, compared with the YSZ (400) reflection of the substrate (Supplementary Fig. 1b), shows three peaks spaced by 120° — the three-fold symmetry expected for the trigonal $YbFe_2O_4$ lattice — locked in azimuth to the substrate. Weak peaks at the intermediate, 60°-offset positions indicate a small minority fraction of the 60°-rotated twin domain, so the film is nearly, but not perfectly, single-domain[1]. The in-plane epitaxial relationship is $(0001)[11\bar{2}0]_{YbFe2O4} \parallel (111)[\bar{1}10]_{YSZ}$[1]. The lattice parameters quoted in Methods (hexagonal setting) were determined from separate static synchrotron X-ray diffraction on beamline BL-4C of the KEK Photon Factory; the laboratory Cu Kα scan of Supplementary Fig. 1a is used here only to confirm the film orientation and phase purity.

**Charge order.** A reciprocal-space scan along $(1/3\ 1/3\ L)$ at room temperature (Supplementary Fig. 2a) shows a regular series of superlattice reflections at half-integer $L$, the $(1/3\ 1/3\ L+1/2)$ reflections of the three-dimensional $Fe^{2+}/Fe^{3+}$ charge order; the reflection followed in the time-resolved measurements is (1/3 1/3 14.5). Their peak intensity is nearly extinguished by 390 K and saturates below ~140 K (Supplementary Fig. 2b), tracking the three-dimensional charge-order parameter of this compound[2], so that at the temperature of the time-resolved experiments the film is deep within the charge-ordered phase.

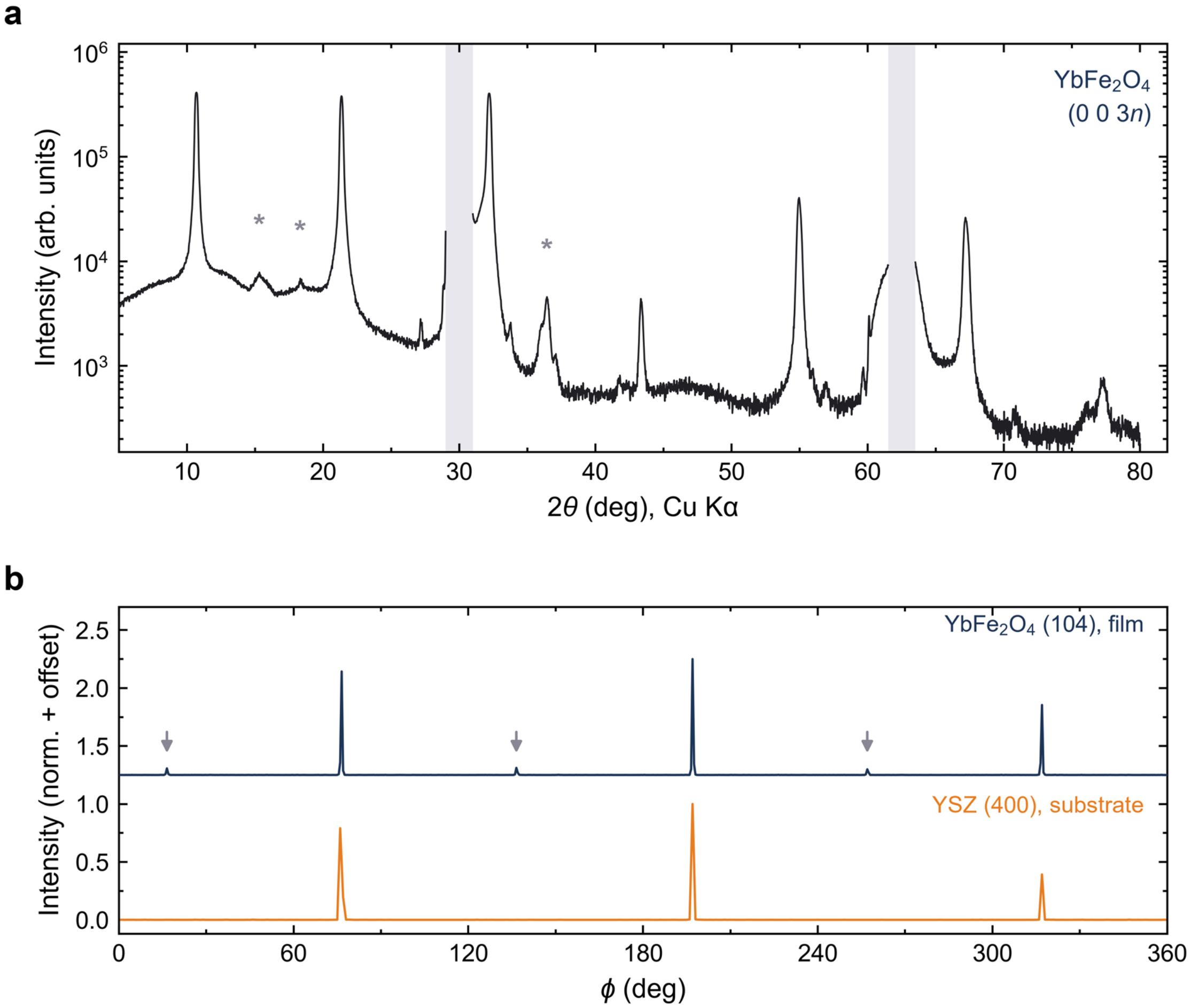

**Supplementary Fig. 1 | Static X-ray characterization of the epitaxial $YbFe_2O_4$ film.** **a**, $\theta$–$2\theta$ scan (Cu Kα; logarithmic intensity scale). Only the (0 0 3$n$) reflections of $YbFe_2O_4$ are observed, confirming a (0001)-oriented, *c*-axis-textured film. The scan was recorded in three angular segments; the shaded bands mark the un-measured $2\theta$ ranges that span the intense YSZ (111) and (222) substrate reflections. Asterisks denote weak reflections from the minor $Fe_3O_4$ and hexagonal-$YbFeO_3$ secondary phases. **b**, Azimuthal ($\varphi$) scan of the $YbFe_2O_4$ (104) film reflection (navy; offset vertically for clarity) and the YSZ (400) substrate reflection (orange); each trace is normalized to its own maximum. The three film peaks, spaced by 120°, are locked in azimuth to the substrate, establishing the epitaxial relationship; the weak peaks at the 60°-offset positions (arrows) arise from a minority fraction of the 60°-rotated twin domain.

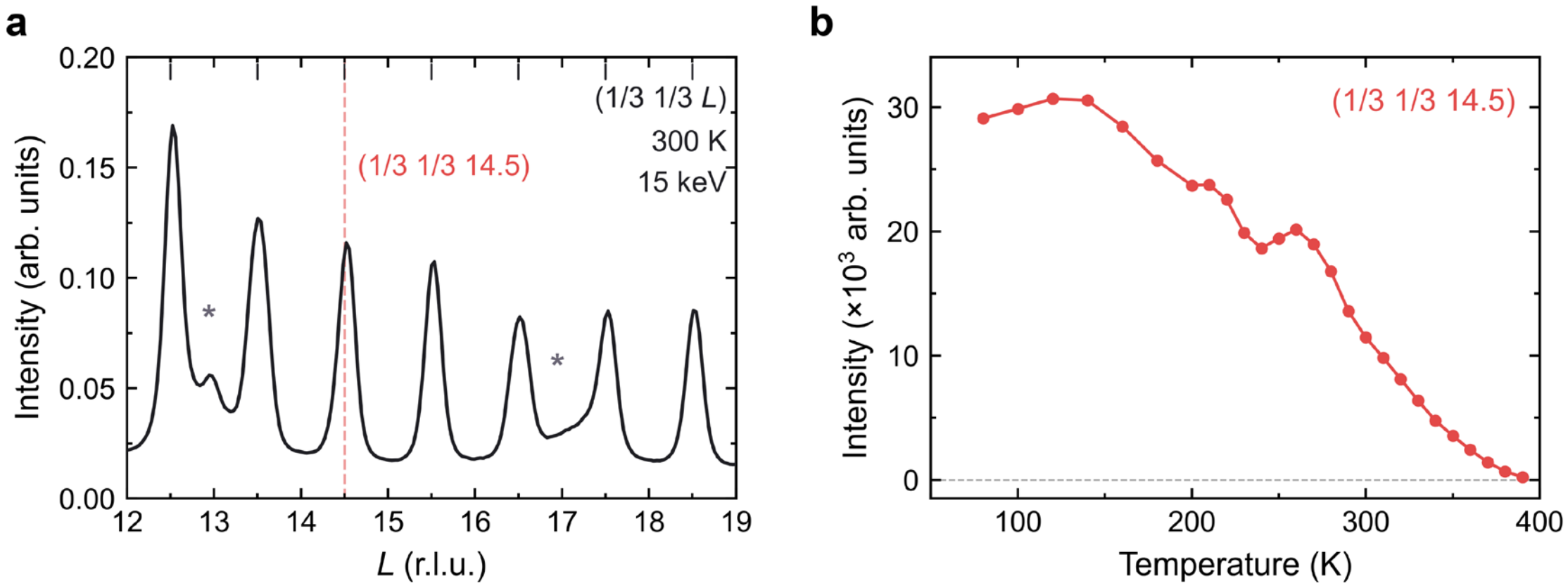

**Supplementary Fig. 2 | Three-dimensional $Fe^{2+}/Fe^{3+}$ charge order in the $YbFe_2O_4$ film. a**, Reciprocal-space scan along (1/3 1/3 $L$) at room temperature. The peaks at half-integer $L$ are the (1/3 1/3 $L$+1/2) superlattice reflections of the three-dimensional charge order; the reflection followed in the time-resolved measurements, (1/3 1/3 14.5), is marked by the dashed line. The scan was measured at room temperature with 15-keV synchrotron radiation. The weak feature at $L \approx 13.0$ and the raised background near $L \approx 16.9$ (asterisks) originate from the minor $Fe_3O_4$ secondary phase. **b**, Peak intensity of the (1/3 1/3 14.5) superlattice reflection versus temperature (static, 80–390 K). The intensity is nearly extinguished by 390 K and saturates below ~140 K, confirming that at the temperature of the time-resolved experiments (room temperature) the film is deep within the three-dimensional charge-ordered phase.

# Supplementary Note 2 — Second-harmonic-generation polarimetry and confirmation of *Cm* symmetry

**Second-harmonic-generation polarimetry.** To verify that the epitaxial $YbFe_2O_4$ film studied in the time-resolved experiments retains the polar, monoclinic charge-ordered structure of bulk $YbFe_2O_4$, we characterized its second-harmonic-generation (SHG) response by rotational-anisotropy polarimetry at room temperature, in the absence of optical pumping, on the same film used throughout the main text. An 800-nm, 90-fs, 1-kHz fundamental beam was reflected from the film, and its linear polarization was rotated through an in-plane angle $\theta$ ($\theta = 0°$ defined along the substrate $[11\bar{2}]$ direction); the intensity of the reflected second-harmonic light, $I_{SH}$, was recorded through an analyzer set parallel to either the $[11\bar{2}]$ or the $[1\bar{1}0]$ in-plane substrate direction (Supplementary Fig. 3).

Each analyzer configuration produces a clear four-lobed ("clover") pattern in $I_{SH}(\theta)$, the hallmark of a well-defined in-plane anisotropy of the second-order susceptibility $\chi^{(2)}$. The two configurations select the two independent in-plane components of the monoclinic *Cm* second-order tensor: for the analyzer $\parallel [11\bar{2}]$ ($\equiv a$), $I_{SH} \propto (d_{11} \cos^2\theta + d_{12} \sin^2\theta)^2$, giving lobes along the $a$ and $b$ axes that nearly vanish along the diagonals between them; for the analyzer $\parallel [1\bar{1}0]$ ($\equiv b$), $I_{SH} \propto (d_{26} \sin 2\theta)^2$, giving lobes along those diagonals that vanish along the axes[3]. A least-squares fit of these forms to the data gives amplitudes analogous to the contracted tensor components: $A$ ($\propto d_{11}$) $= 0.168 \pm 0.004$ and $B$ ($\propto d_{12}$) $= -0.176 \pm 0.004$ ($R^2 = 0.82$) for the analyzer $\parallel [11\bar{2}]$ data, and an amplitude equivalent to $d_{26} = 0.169 \pm 0.003$ ($R^2 = 0.77$) for the analyzer $\parallel [1\bar{1}0]$ data; the resulting ratio, $d_{11} : d_{12} : d_{26} \approx 1 : -1.05 : 1.01$, is comparable in sign and order of magnitude to that reported for other epitaxial $YbFe_2O_4$ films and bulk single crystals ($1 : -1.1 : 1.5$)[3,4], and is inconsistent with a higher-symmetry (three-fold or centrosymmetric) in-plane arrangement. The orientation of the patterns further shows that the film’s in-plane crystallographic axes $a$ and $b$ are locked to the substrate $[11\bar{2}]$ and $[1\bar{1}0]$ directions, respectively[3]. Together with the diffraction data of Supplementary Note 1, this confirms that the photoexcited film is a polar, *Cm*-symmetric single crystal with the W-layer charge-ordered structure of Fig. 1a,b, in the same crystallographic frame used to describe the time-resolved measurements.

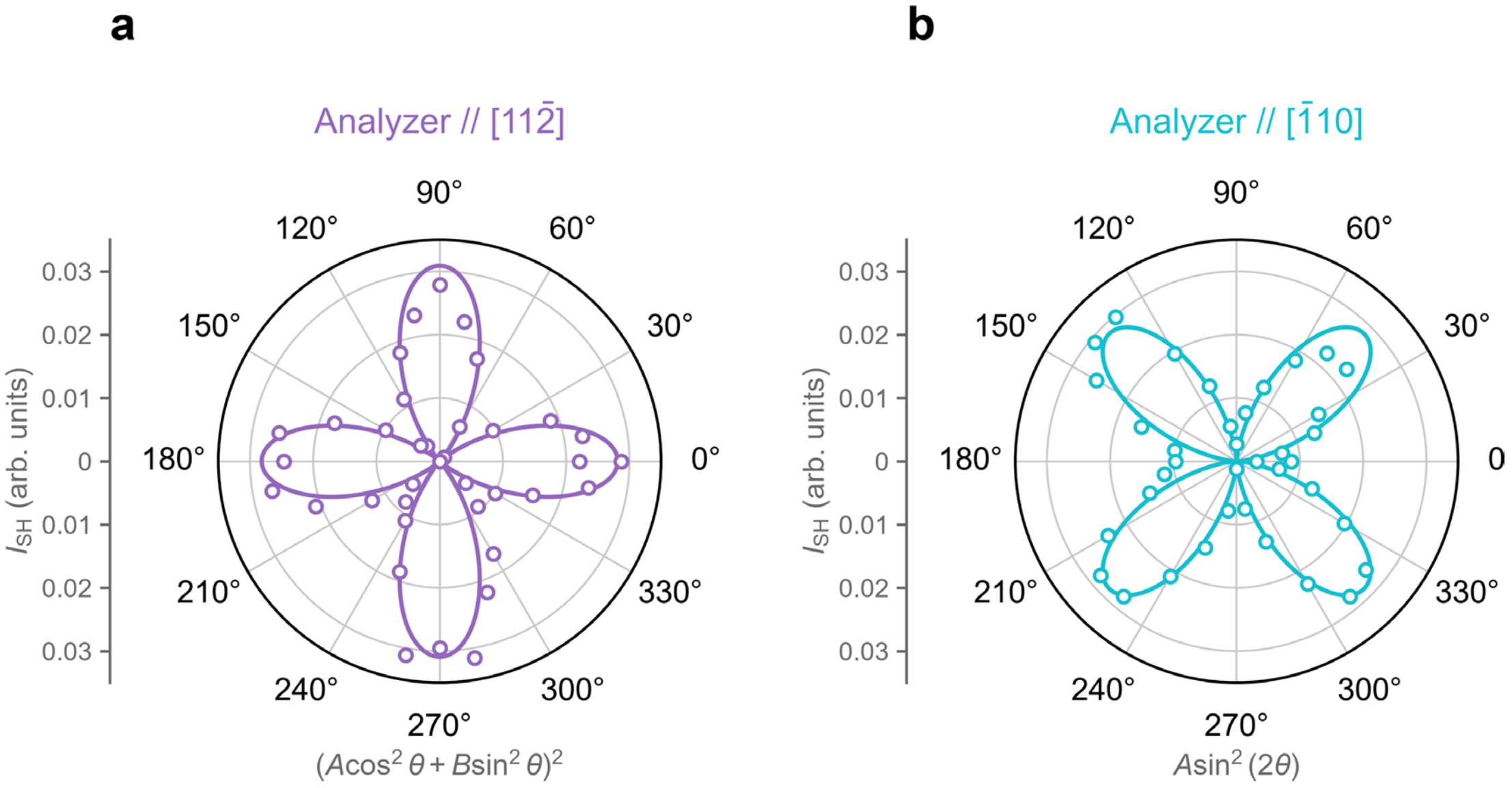

**Supplementary Fig. 3 | Rotational-anisotropy second-harmonic-generation (SHG) polarimetry of the $YbFe_2O_4$ film.** **a**,**b**, Second-harmonic intensity $I_{SH}$ (arbitrary units) as a function of the in-plane angle $\theta$ of the incident linearly polarized fundamental beam (800 nm, 90 fs, 1 kHz; $\theta = 0°$ along the substrate $[11\bar{2}]$ direction), measured in reflection geometry at room temperature without optical pumping, with the analyzer parallel to the substrate $[11\bar{2}]$ direction (**a**, purple) and parallel to $[\bar{1}10]$ (**b**, teal). Open circles, data; solid curves, least-squares fits to the monoclinic $Cm$ forms, $I_{SH} \propto (A \cos^2\theta + B \sin^2\theta)^2$ (**a**) and $I_{SH} \propto A \sin^2(2\theta)$ (**b**), with the fitted amplitudes given in Supplementary Note 2. The vertical axis to the left of each panel is a linear $I_{SH}$ scale, with zero at the panel's mid-height (0°/180°) and magnitude increasing symmetrically upward and downward. The two configurations show the four-lobed pattern of a single in-plane mirror plane, oriented along the *a*/*b* axes in **a** and along the diagonals between them in **b**, consistent with the polar, $Cm$-symmetric charge-ordered structure of bulk $YbFe_2O_4$.

# Supplementary Note 3 — Full time evolution of the (0 0 9) and (1/3 1/3 14.5) fit parameters

**Complete fit-parameter time evolution.** Each diffraction profile of the (0 0 9) fundamental and (1/3 1/3 14.5) charge-order superlattice reflections was fit with a Gaussian on a linear background, yielding a peak position, a peak intensity (Gaussian height) and a peak width at every pump–probe delay. The main text plots only one channel of each: the position shift of (0 0 9), $\Delta q(t)$ (Fig. 2a, X-ray free-electron laser, XFEL; Fig. 2d, synchrotron radiation, SR), and the intensity change of (1/3 1/3 14.5), $\Delta I/I(t)$ (Fig. 2b, XFEL; Fig. 2e, SR). Here we present every channel of both reflections, from the femtosecond-to-picosecond XFEL data (Supplementary Fig. 4) and the 0.5-ns-to-100-ns SR data (Supplementary Fig. 5). All measurements were taken at the main-text X-ray-diffraction fluence, 3.7 mJ $cm^{-2}$.

**(0 0 9), femtoseconds to picoseconds (Supplementary Fig. 4).** Supplementary Fig. 4a compares the (0 0 9) diffraction profile before photoexcitation with that at +15 ps, near the delay of maximum displacement: the peak shifts rigidly to lower $q$ — the transient *c*-axis expansion tracked as $\Delta q(t)$ in Fig. 2a, reproduced in Supplementary Fig. 4c ($\Delta q$ reaches $-1.1 \times 10^{-3}$ $Å^{-1}$ at ~16 ps) — with no accompanying change in its height or shape. Over the full window from −5 to 50 ps (Supplementary Fig. 4b,d), the fractional change in peak intensity, $\Delta I/I$, and in peak width, $\Delta w/w$, both remain zero within the fit uncertainty (mean magnitudes < 0.3% and < 0.1%, respectively, against per-point uncertainties of ~2–3%). Since the width is unchanged, the integrated intensity ($\propto$ height × width) is likewise unchanged.

**The nanosecond regime (Supplementary Fig. 5).** For the (0 0 9) reflection, the SR data reproduce the picture from the XFEL data over the full nanosecond window. The peak position develops the shift shown in Fig. 2d, reaching $\Delta q \approx -1.3 \times 10^{-3}$ $Å^{-1}$ and then recovering slowly out to 100 ns (Supplementary Fig. 5c). Its intensity change is at most a percent-level reduction (Supplementary Fig. 5a) — not resolved beyond the noise, and consistent with a small Debye–Waller reduction on lattice heating — and its width shows only a small ($\lesssim 3\%$) transient broadening near $t = 0$ that relaxes as the position recovers (Supplementary Fig. 5e), consistent with a transient, depth-dependent *c*-axis strain profile that becomes more uniform as the lattice relaxes. For the (1/3 1/3 14.5) superlattice reflection, the intensity collapses to $\Delta I/I \approx -0.65$ by ~1 ns and partially recovers by 100 ns (Supplementary Fig. 5b; the trace of Fig. 2e); its peak position shows at most a small negative shift ($\lesssim 2 \times 10^{-3}$ $Å^{-1}$, Supplementary Fig. 5d). Its width — already broad in the static state, set by a finite charge-order correlation length — is not usefully constrained by these measurements: any transient change is below what can be resolved here, and the large scatter in Supplementary Fig. 5f is dominated by fit noise, which worsens as the reflection weakens, rather than a physical broadening.

**Summary.** Across both time regimes and both reflections, the fundamental reflection responds essentially only in peak position (a uniform *c*-axis strain), while the superlattice reflection responds essentially only in peak intensity (loss of charge order) — each in the way anticipated in the main text. In particular, the absence of a coherent ~1.4-THz oscillation in the (0 0 9) reflection holds in all three fit channels — position, intensity and width — consistent with assigning the coherent mode to an in-plane shear ($u_{IS}$) that leaves the *c*-axis lattice unaffected.

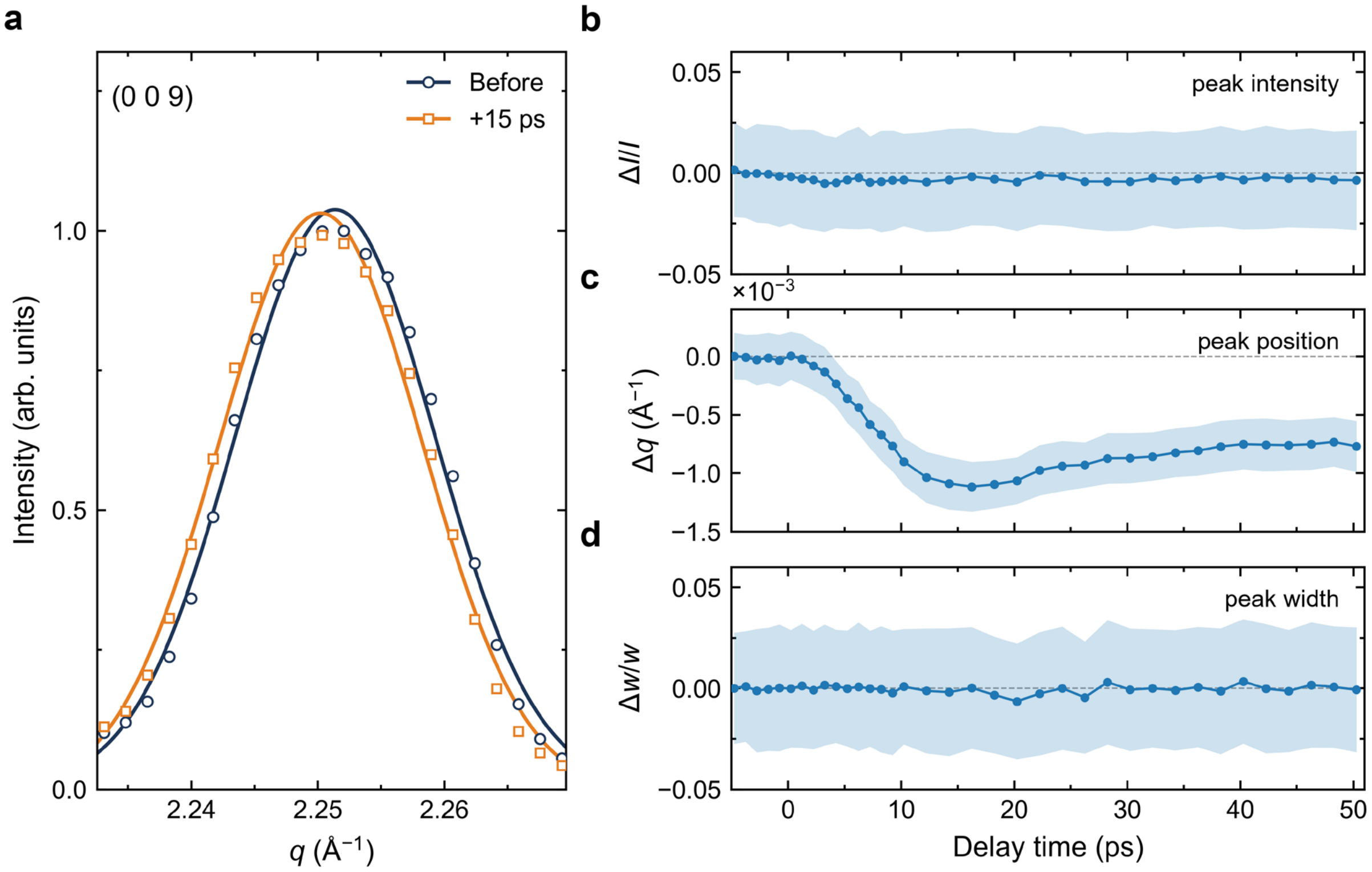

**Supplementary Fig. 4 | Complete fit-parameter time evolution of the (0 0 9) fundamental reflection, measured with the X-ray free-electron laser (XFEL; −5 to 50 ps; excitation fluence 3.7 mJ $cm^{-2}$, as in the main text). a**, (0 0 9) diffraction profile before photoexcitation (navy circles) and at +15 ps (orange squares), near the delay of maximum displacement; the intensity is normalized to the pre-excitation peak

height. Solid lines are Gaussian-core fits over a 2.228–2.271 $Å^{-1}$ window; the asymmetric tail is not reproduced, which lowers the fitted +15-ps peak height by ~0.7% relative to the data. Momentum transfer $q = 4\pi \sin \theta/\lambda$, with $\lambda$ corresponding to a photon energy of 10 keV. The peak shifts rigidly to lower $q$ with no change in height. **b**, Fractional change in peak intensity (Gaussian height), $\Delta I/I$; "on" and "off" denote with and without photoexcitation. **c**, Peak-position shift converted to momentum transfer, $\Delta q = (2\pi \cos \theta/\lambda)(\mu_{on} - \mu_{off})$, $\mu$ being the Gaussian centre; this is the same quantity as $\Delta q(t)$ in main-text Fig. 2a, reproduced here alongside the other fit channels ($\Delta q$ reaches $-1.1 \times 10^{-3}$ $Å^{-1}$ at ~16 ps). **d**, Fractional change in peak width, $\Delta w/w$. In **b–d** the fit-channel order matches Supplementary Fig. 5, shaded bands are the propagated $1\sigma$ uncertainty of the Gaussian peak fit, and **b** and **d** are zero within error over the full range.

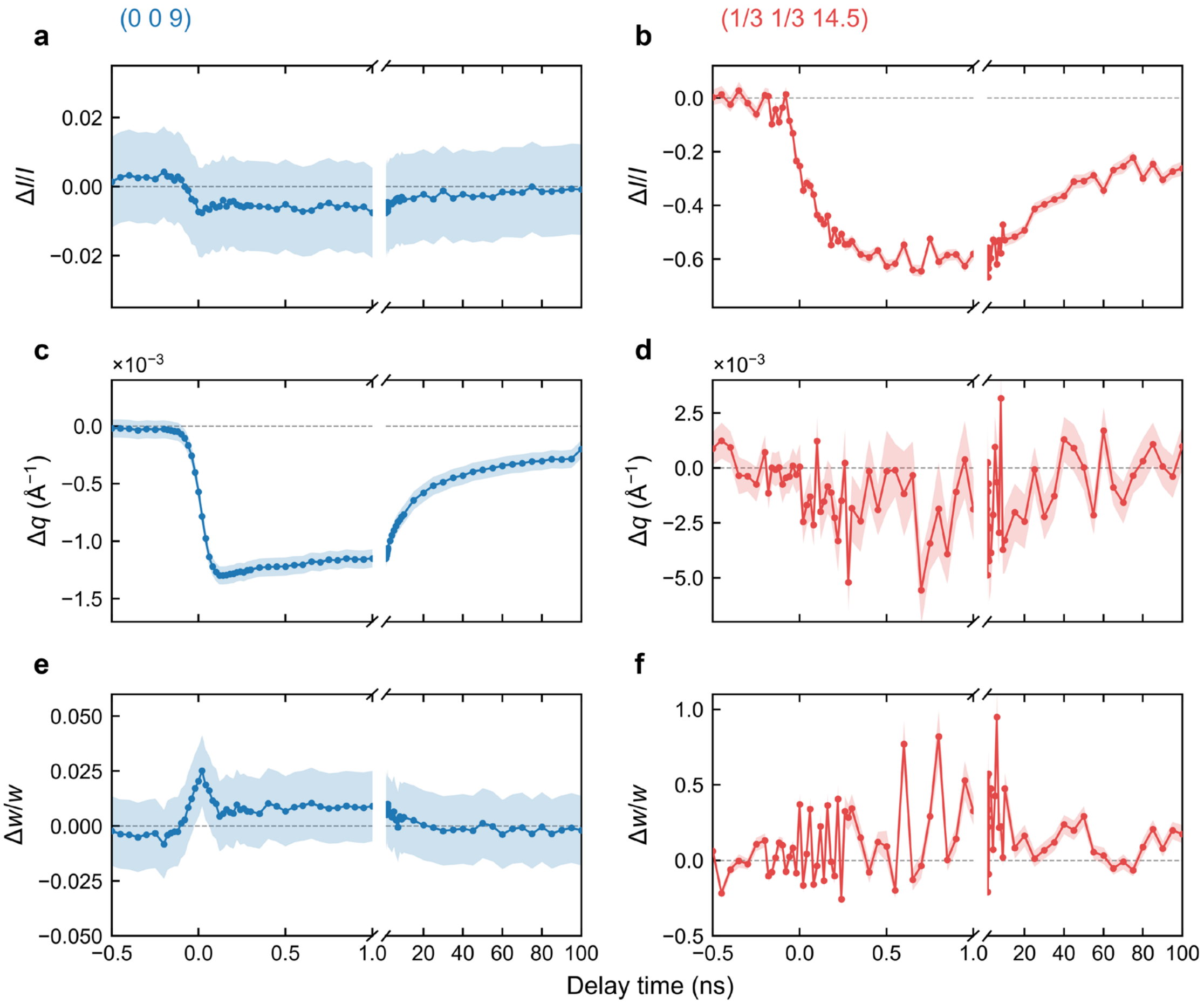

**Supplementary Fig. 5 | Complete fit-parameter time evolution of the (0 0 9) fundamental and (1/3 1/3 14.5) charge-order superlattice reflections, measured with synchrotron radiation (SR; −0.5 ns to 100 ns; delay-time axis broken at 1 ns, as in main-text Fig. 2d,e; excitation fluence 3.7 mJ $cm^{-2}$).** Panels **a**, **c**, **e** are the (0 0 9) fundamental reflection (blue); panels **b**, **d**, **f** are the (1/3 1/3 14.5) superlattice

reflection (red). **a**,**b**, Normalized intensity change, $\Delta I/I$. **c**,**d**, Peak-position shift converted to momentum transfer, $\Delta q = (2\pi \cos \theta/\lambda)\Delta(2\theta)$, with $\lambda$ corresponding to a photon energy of 15 keV and $\theta$ the static peak position. **e**,**f**, Fractional peak-width change, $\Delta w/w$, normalized to the mean over negative delays. Shaded bands are the propagated $1\sigma$ uncertainty of the Gaussian peak fit. Panel **c** is the same quantity as main-text Fig. 2d and panel **b** the same quantity as main-text Fig. 2e, reproduced here alongside the other fit channels. The (0 0 9) width (**e**) shows only a small ($\lesssim 3\%$) transient broadening near zero delay. The (1/3 1/3 14.5) width (**f**) is already broad in the static state, set by a finite charge-order correlation length, and is not usefully constrained by these measurements; the large scatter is dominated by fit noise, which grows as the reflection weakens.

## Supplementary Note 4 — Fluence dependence of the photoinduced responses

**Fluence dependence — amplitude.** To establish the excitation regime of the measurements, we recorded the two principal X-ray-diffraction observables and the reflected *ab*-plane SHG intensity as a function of pump fluence, each at a fixed pump–probe delay near its extremum: the (0 0 9) peak-position shift, $\Delta q$, at +15 ps, the (1/3 1/3 14.5) superlattice intensity change, $\Delta I/I$, at 150 fs (both XFEL), and the SHG intensity change, $\Delta I/I$, at 0.4 ps (Supplementary Fig. 6).

Over the ranges measured (0.5–5.1 mJ $cm^{-2}$ and 0.5–4.0 mJ $cm^{-2}$, respectively) both X-ray quantities are linear in fluence, with an intercept consistent with zero: $\Delta q = (-3.0 \times 10^{-4}\ \text{Å}^{-1}$ per mJ $cm^{-2}) \times F$, intercept $(-2 \pm 3) \times 10^{-5}\ \text{Å}^{-1}$; and $\Delta I/I = (-0.024$ per mJ $cm^{-2}) \times F$, intercept $(1 \pm 3) \times 10^{-3}$. Over the same range the (0 0 9) peak amplitude and width show no fluence dependence (both flat to within ~0.5%), consistent with Supplementary Note 3.

The SHG intensity change behaves differently (Supplementary Fig. 6c): it is sublinear in fluence, following a line up to ~2.4 mJ $cm^{-2}$ and then flattening, with the three highest-fluence points ($\gtrsim 3$ mJ $cm^{-2}$) equal within scatter at $\Delta I/I \approx -0.26$ — the *ab*-plane SHG intensity is suppressed to ~75% of its static value but no further, even at the highest fluences applied. The main-text SHG measurement (3.2 mJ $cm^{-2}$) therefore lies at the start of this plateau. Because the SHG collapse is limited by the ~100-fs instrument response (Fig. 2c), this saturation of the SHG *amplitude* does not bear on the *timescale* of the collapse, which is the only SHG quantity used in the main text. That a large *ab*-plane SHG response survives even strong photoexcitation is consistent with the photoexcited in-plane charge order retaining local order, rather than being driven to a fully valence-averaged, non-polar state (main text).

**Fluence dependence — dynamics.** To check that the response *dynamics* are also fluence-independent, we recorded the full pump–probe delay scan of the (1/3 1/3 14.5) superlattice reflection at three fluences (3.7, 1.86 and 0.93 mJ $cm^{-2}$; Supplementary Fig. 7a). The depth of the response scales with fluence, but when each trace is divided by the fluence itself the three curves collapse approximately onto a single trace (Supplementary Fig. 7b), consistent with the linear, near-zero-intercept fluence scaling established above: the sub-100-fs collapse, the dip and partial recovery associated with the coherent oscillation, and the plateau level are all essentially fluence-independent. Only the amplitude of the response scales with fluence; its dynamics do not.

The linear amplitude scaling of the X-ray-diffraction responses, with a vanishing intercept, together with their fluence-independent dynamics, shows that these measurements — including those at the main-text fluence of 3.7 mJ $cm^{-2}$ (dotted line in Supplementary Fig. 6a,b) — lie within the linear-response regime, so that the reported X-ray timescales are not distorted by saturation or other nonlinear effects. Because the femtosecond-resolution (XFEL) and nanosecond-resolution (synchrotron-radiation) X-ray-diffraction measurements were all performed at this same fluence, this conclusion applies equally to both.

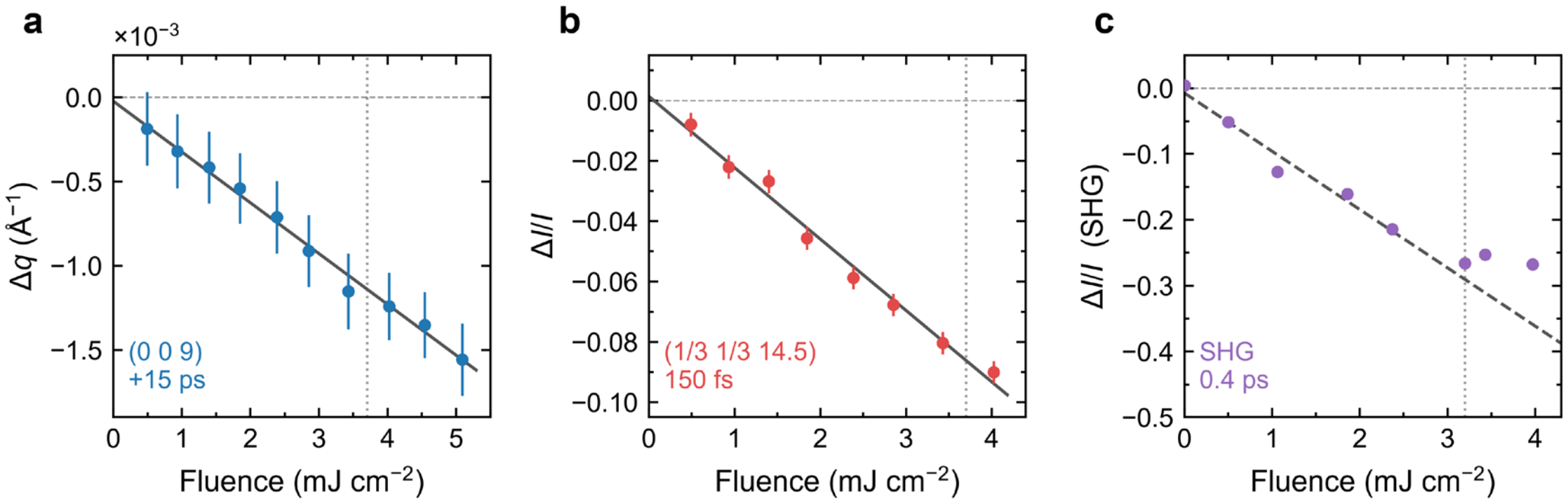

**Supplementary Fig. 6 | Amplitude of the photoinduced responses versus pump fluence, measured with the X-ray free-electron laser (XFEL) and by second-harmonic generation (SHG).** **a**, Peak-position shift of the (0 0 9) fundamental reflection (blue), $\Delta q = (2\pi \cos\theta/\lambda)(\mu_{on} - \mu_{off})$ with $\lambda$ corresponding to a photon energy of 10 keV and $\mu$ the Gaussian centre, at a fixed pump–probe delay of +15 ps. **b**, Fractional intensity change of the (1/3 1/3 14.5) charge-order superlattice reflection (red), $\Delta I/I = I_{on}/I_{off} - 1$, at a fixed delay of 150 fs; "on" and "off" denote with and without photoexcitation. In **a** and **b** the solid grey lines are linear fits, drawn only over the measured range; the fitted intercepts are consistent with zero. Error bars in **a** are the $1\sigma$ uncertainty of the Gaussian peak fit; error bars in **b** are from counting statistics. **c**, Fractional change of the reflected *ab*-plane SHG intensity (purple), $\Delta I/I$, at a fixed pump–probe delay of 0.4 ps — just after the instrument-response-limited collapse. In contrast to the X-ray responses, this quantity is sublinear in fluence: it follows a line up to ~2.4 mJ $cm^{-2}$ and then flattens, with the three highest-fluence points ($\gtrsim$ 3 mJ $cm^{-2}$) equal within scatter at $\Delta I/I \approx -0.26$ — the SHG intensity is suppressed to ~75% of its static value but no further. The dashed grey line is a linear fit to the points at $\leq$ 2.4 mJ $cm^{-2}$, extrapolated to show the roll-off; no per-point uncertainty is available for these data (point-

to-point scatter of the high-fluence points ~0.02). The dotted vertical lines mark the fluences used in the main text: 3.7 mJ $cm^{-2}$ for X-ray diffraction (**a**,**b**) and 3.2 mJ $cm^{-2}$ for SHG (**c**).

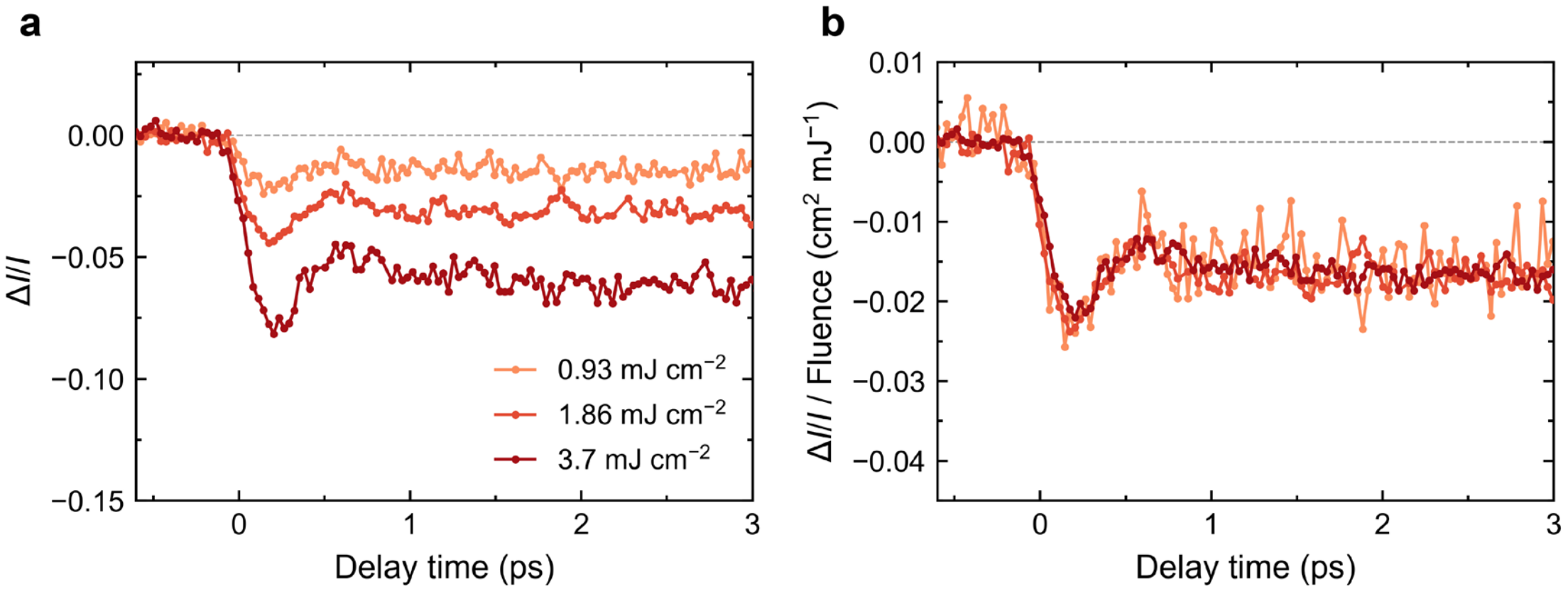

**Supplementary Fig. 7 | Fluence-independence of the (1/3 1/3 14.5) superlattice-reflection dynamics, measured with the X-ray free-electron laser (XFEL).** **a**, Pump–probe delay scans of $\Delta I/I$ at three excitation fluences (3.7, 1.86 and 0.93 mJ $cm^{-2}$; dark to light red), from −0.6 to 3 ps in 30-fs steps. Each trace is baseline-subtracted and plotted against delay relative to a common time zero, $t_0$. **b**, The same traces, each divided by the fluence, $F$, itself. Consistent with the linear, near-zero-intercept fluence scaling established in Supplementary Fig. 6b, the three curves collapse approximately onto a single trace, showing that the sub-100-fs collapse, the dip and partial recovery associated with the coherent oscillation, and the plateau level are all essentially fluence-independent; only the response amplitude scales with fluence.

# Supplementary References